\documentclass[11pt,letterpaper]{article}

\usepackage[margin=1in]{geometry}

\usepackage{graphicx}
\usepackage{xcolor}
\usepackage{hyperref}
\hypersetup{
  colorlinks=true,
  citecolor=magenta,
  linkcolor=magenta,
  urlcolor=magenta,
  filecolor=magenta,
  anchorcolor=magenta
}

\usepackage{authblk}

\usepackage{caption}
\usepackage{subcaption}
\usepackage{float}
\usepackage{stfloats}
\usepackage{booktabs}
\usepackage{mathtools}
\usepackage{amssymb}
\usepackage{bm}

\let\norm\undefined
\DeclarePairedDelimiter\norm{\lVert}{\rVert}

\DeclareMathOperator*{\argmin}{arg\,min}

\usepackage[sorting=none,style=ieee,citestyle=numeric,doi=true,url=false]{biblatex}
\newif\iffullfigures
\fullfigurestrue

\begin{document}

\title{Clustering principal stress directions for modular beam network design using machine learning}

\author[1]{Rafael Pastrana
\thanks{Corresponding author. Princeton Laboratory for Artificial Intelligence, Princeton University, USA.
\texttt{arpastrana@princeton.edu}}}
\author[2]{Robin Oval}
\author[3]{Sigrid Adriaenssens}
\author[1]{Ryan P. Adams}

\affil[1]{Laboratory for Intelligent and Probabilistic Systems, Computer Science, Princeton University, USA}
\affil[2]{Navier, CNRS, Univ Gustave Eiffel, ENPC, Institut Polytechnique de Paris, Marne-la-Vall\'ee, France}
\affil[3]{Form Finding Lab, Civil and Environmental Engineering, Princeton University, USA}

\date{}
\maketitle



\newcommand{\position}{\mathbf{x}}

\newcommand{\stressfield}{\mathbf{V}}
\newcommand{\stressdirection}{\mathbf{v}}

\newcommand{\cluster}{\mathcal{C}}
\newcommand{\centroids}{\mathbf{C}}
\newcommand{\centroid}{\boldsymbol{\mu}}

\newcommand{\clusteredstressfield}{\bar{\stressfield}}
\newcommand{\clusteredstressdirection}{\bar{\stressdirection}}

\newcommand{\cosinedistance}{d}
\newcommand{\cosinedistancematrix}{\mathbf{D}}

\newcommand{\error}{\mathcal{L}}

\newcommand{\attention}{a}


\begin{abstract}
Aligning a beam network with the principal stress directions reduces material demand in floor slabs and roof structures.
However, such stress-aligned networks comprise curved members and custom joints whose specialized fabrication limits practical adoption.
This is in contrast to standardized construction in the industry, where the production of straight elements and repeatable connectors is widespread.
To bridge this gap, we present a data-driven method to design planar beam layouts buildable from orthogonal modules that approximate the principal stress directions.
We cast layout generation as a segmentation problem on a continuous design domain.
A clustering algorithm groups the principal stress directions into a target number of clusters using cosine distances and computes a representative vector per cluster.
These vectors orient regions on the design domain that, through numerical integration, evolve into modules of straight beams meeting at ninety degrees.
We demonstrate this approach by revisiting the design of a historical beam network with a circular boundary.
Over ninety percent of the beams in a modular layout with only three clusters connect perpendicularly, making it nearly as fabrication-efficient as a single orthogonal grid.
Relative to a stress-aligned baseline, the resulting layout decreases the number of connector types tenfold while retaining over seventy percent of the stiffness gain.
We further validate our method's fabrication and mechanical feasibility with a physical model.
This work advances the design of material-minimizing yet buildable structures with machine learning.
\end{abstract}




\section{Introduction}\label{sec:intro}

\begin{figure*}[t!]
\centering

\begin{subfigure}[b]{\textwidth}
  \centering
  \captionsetup{justification=centering}
  \begin{subfigure}[t]{0.24\textwidth}
    \centering
    \includegraphics[width=\linewidth,height=2.7cm]{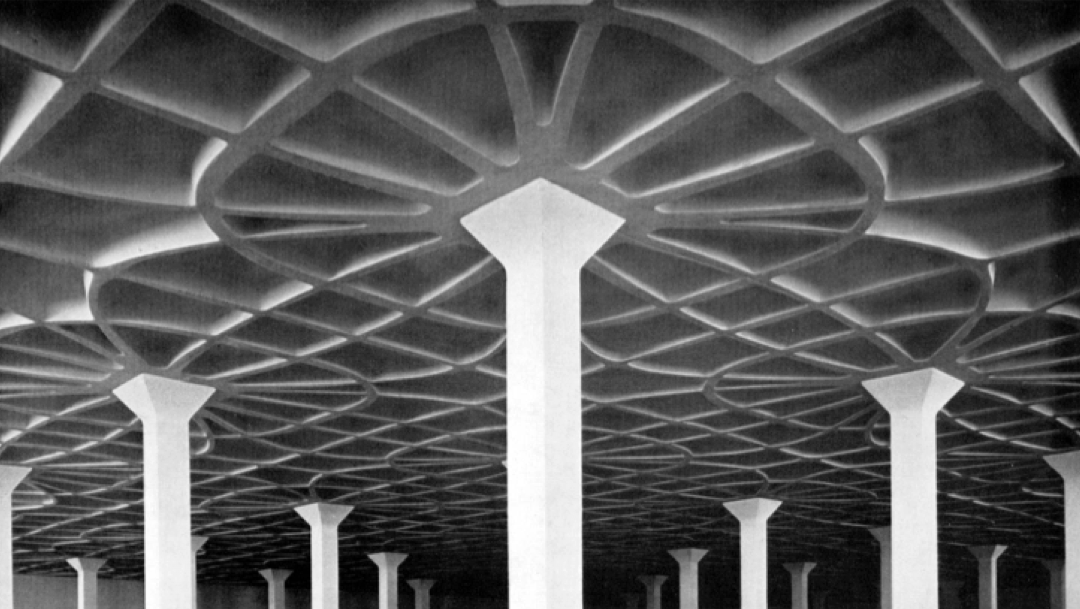}
    \caption{Gatti wool factory\\Pier Luigi Nervi~\cite{nervi_aestheticstechnologybuildings_1965}}\label{fig:precedents:nervi}
  \end{subfigure}
  \begin{subfigure}[t]{0.24\textwidth}
    \centering
    \includegraphics[width=\textwidth,height=2.7cm]{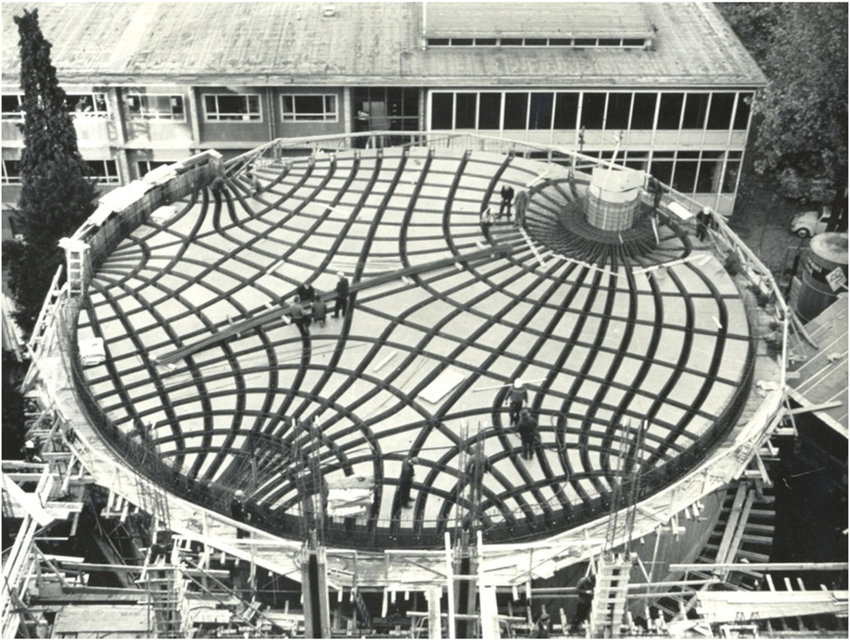}
    \caption{University of Freiburg\\Hans-Dieter Hecker~\cite{hecker_entwurfeundbauten_2009}}\label{fig:precedents:hecker}
  \end{subfigure}
  \begin{subfigure}[t]{0.24\textwidth}
    \centering
    \includegraphics[width=\linewidth,height=2.7cm]{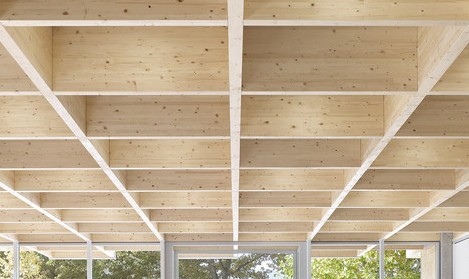}
    \caption{Timber lattice\\Photo: Guido Erbring}\label{fig:precedents:timber}
  \end{subfigure}
  \begin{subfigure}[t]{0.24\textwidth}
    \centering
    \includegraphics[width=\linewidth,height=2.7cm]{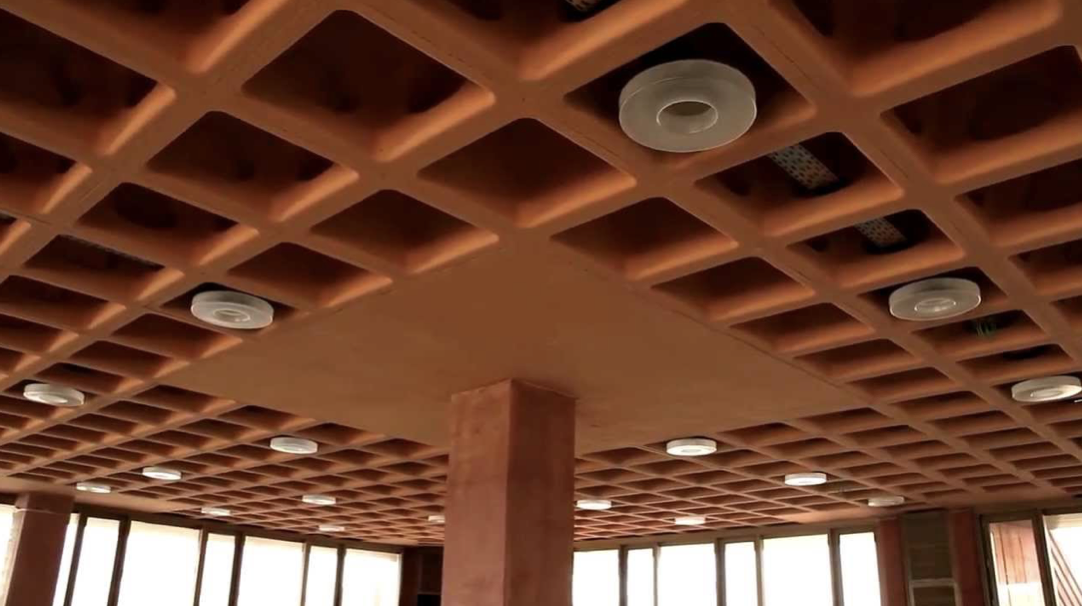}
    \caption{Concrete waffle slab\\Photo: Alarcón+Asociados}\label{fig:precedents:waffle}
  \end{subfigure}
\end{subfigure}
\caption{Stress-aligned beam networks, such as the ribbed concrete slabs of Nervi and Hecker, necessitate curved members and custom formwork for construction. Meanwhile, current building practice is optimized for the production of straight members and orthogonal joints across material systems.}\label{fig:precedents}
\end{figure*}

The design of beam networks aligned with the principal stress directions enables the production of mechanically efficient structures such as floor slabs, canopies, and roofs~\cite{pastrana_computingrebarlayouts_2023}.
These horizontally spanning systems reduce the material volume required to resist external loads if their constituent elements are arranged in a layout that follows the principal stress directions, an optimal force flow in a planar material continuum~\cite{hibbeler_mechanicsmaterials_2017}.
Early precedents featuring stress-aligned layouts can be traced back to the reticulated concrete slabs of Pier Luigi Nervi in Italy~\cite{nervi_aestheticstechnologybuildings_1965} and Hans-Dieter Hecker~\cite{hecker_entwurfeundbauten_2009} in Germany.
They performed photoelasticity analyses to study and materialize the flow of forces in a structure, as shown in Figure~\ref{fig:precedents:nervi} and Figure~\ref{fig:precedents:hecker}.
These seminal examples motivate current efforts to design material-minimizing beam networks leveraging modern structural analysis and stress line tracing tools~\cite{preisinger_karambatoolkitparametric_2014a,halpern_ribbedfloor_2013}, especially as cities densify rapidly and the embodied carbon of conventional flooring and roofing systems remains alarmingly high~\cite{dunant_goodearlystage_2021}.
 
Despite the promise of structural efficiency, stress-aligned beam networks have struggled to permeate architecture and engineering practice because of the elevated effort involved in manufacturing them.
A principal stress field is topologically irregular and geometrically complex, and orienting a beam network along the force flow results in beam layouts with curved elements and custom connectors that are challenging to build economically today without access to specialized fabrication technologies such as multi-axis milling or 3D printing.
This specialization contrasts with standardized construction in industry, where straight members and planar components are commonly produced through processes such as roll forming, unidirectional extrusion, and laser-cutting, and then assembled into repeatable modules~\cite{oval_nervipuzzletopologically_2024}.
Examples of these standardized systems include reinforcement mats, orthogonal waffle slabs, and cross-laminated timber lattices (see Figure~\ref{fig:precedents:timber} and Figure~\ref{fig:precedents:waffle}).
The appealing maturity of standardized construction propels the design of floor and roof structures with simple grid layouts at the expense of increasing a structure's material footprint due to potentially weaker mechanical performance.

Another plausible consideration for the limited presence of stress-aligned beam networks is the lack of computational approaches to mediate between structural and fabrication requirements, as they pose conflicting goals.
Advances in machine learning open opportunities to close this gap.
In particular, unsupervised learning approaches such as dimensionality reduction, image segmentation, and data clustering show promise as a means to identify recurrent motifs in a structure and synthesize them into repeatable modules for streamlined fabrication.
Previous works have used clustering to reduce node customization in truss networks, either by grouping similar connections based on equivariant representations of geometry and force demand~\cite{lee_sphericalharmonicshape_2022} or by minimizing distances between matched vertex pairs via singular value decomposition~\cite{liu_reducingnumberdifferent_2023}.
These precedents, however, modify the shape of a structure with a fixed layout in a top-down manner.
Bottom-up, data-driven methods that distill the key directional information encoded by a principal stress field to generate structure-aware beam layouts compatible with standardized construction are thus desirable but remain underexplored.

This paper proposes a method to design layouts for planar beam networks composed of modules of straight beams interconnected at ninety degrees, employing machine learning.
The shape and orientation of these modules approximate the main trajectories of a principal stress field to enhance the layout's structural performance (Figure~\ref{fig:pipeline}).
To capture these trajectories, a clustering algorithm iteratively partitions the principal stress directions into a target number of clusters based on directional similarity, as Section~\ref{sec:method} describes.
Every original direction in the stress field is then substituted with the representative vector of its assigned cluster.
The output clusters define regions of the beam layout on the design domain.
Within each region, an orthogonal beam grid is oriented by the cluster representative vector and trimmed to the region's boundary, where fabrication complexity is localized.
A key feature of this work is a distance metric that quantifies angular distortion, rather than spatial distance, to minimize the misalignment between the initial and the clustered field.
We demonstrate the applicability of this method with a case study and a physical model in Section~\ref{sec:case_study}, and make concluding remarks in Section~\ref{sec:conclusion}.


\section{Method}\label{sec:method}

\begin{figure*}[t]
    \centering
    \includegraphics[width=0.95\textwidth]{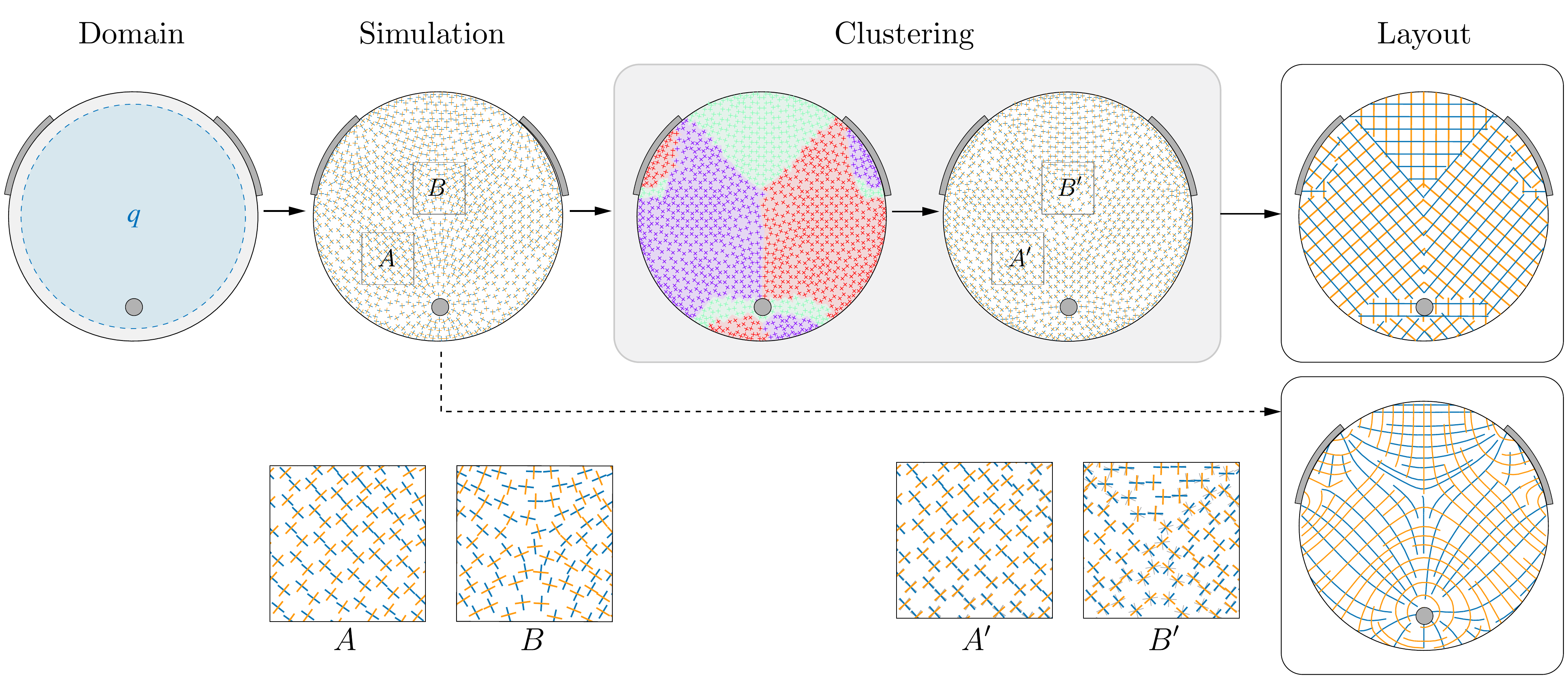}
    \caption{Given a design domain and boundary conditions, we compute the principal stress field under external loads $q$ with finite element analysis. We then split the field into clusters ($k=3$ here) and compute one representative vector per cluster. The clustered field guides the generation of a modular beam layout from orthogonal grids. As the callouts show, the input and output fields align well within regions, and the error is concentrated at the interfaces.
    }\label{fig:pipeline}
\end{figure*}

The inputs to our method are (1) a principal stress field, computed for given support and load conditions on a design domain, and (2) the number of clusters $k$ to create.
Then, we apply the directional clustering approach described in Section~\ref{sec:clustering} to compute a simplified representation of the input field.
The output, a clustered stress field, is finally used as the basis to generate a modular beam layout (Section~\ref{sec:layouts}).
Figure~\ref{fig:pipeline} provides a graphical summary of the full pipeline.

\subsection{Principal stress directions}\label{sec:stresses}

We begin by computing principal stress directions over a target design domain.
They describe an ideal force flow for mechanical efficiency in a planar continuum.
Each of the two principal stress directions acting at a point is a vector $\stressdirection_i\in\mathbb{R}^2$.
Together, they form a local frame in which normal stresses are extremal and shear stresses vanish.
The orientations and magnitudes of these directions can be obtained with Mohr's circle~\cite{hibbeler_mechanicsmaterials_2017}.
To generate them under a given load case, we mesh the design domain with $n$ finite elements, assign isotropic material properties, and perform a structural analysis.
Although both groups of principal stress directions formally define a cross field on the domain, we work with only one of them for simplicity and encode it as a vector field in $\mathbb{R}^{n\times2}$, a more compact data representation.
In addition, since the principal stress directions are sign-indeterminate (i.e., $\stressdirection_i$ and $-\stressdirection_i$ represent the same absolute direction), we restrict the field to one half of the Cartesian plane to facilitate clustering.

\subsection{Directional clustering}\label{sec:clustering}

Our goal is to control the number of vectors needed to encode a principal stress field while capturing as much of its directional information as possible.
This task can be approached as a clustering problem, where the individual directions $\stressdirection_i$ are grouped together based on feature similarity and then replaced by a representative vector $\centroid_j$ that best approximates all the elements in cluster $\cluster_j$, for $j=1,\ldots,k$.

\begin{figure*}[t]
    \centering
    \includegraphics[width=\textwidth]{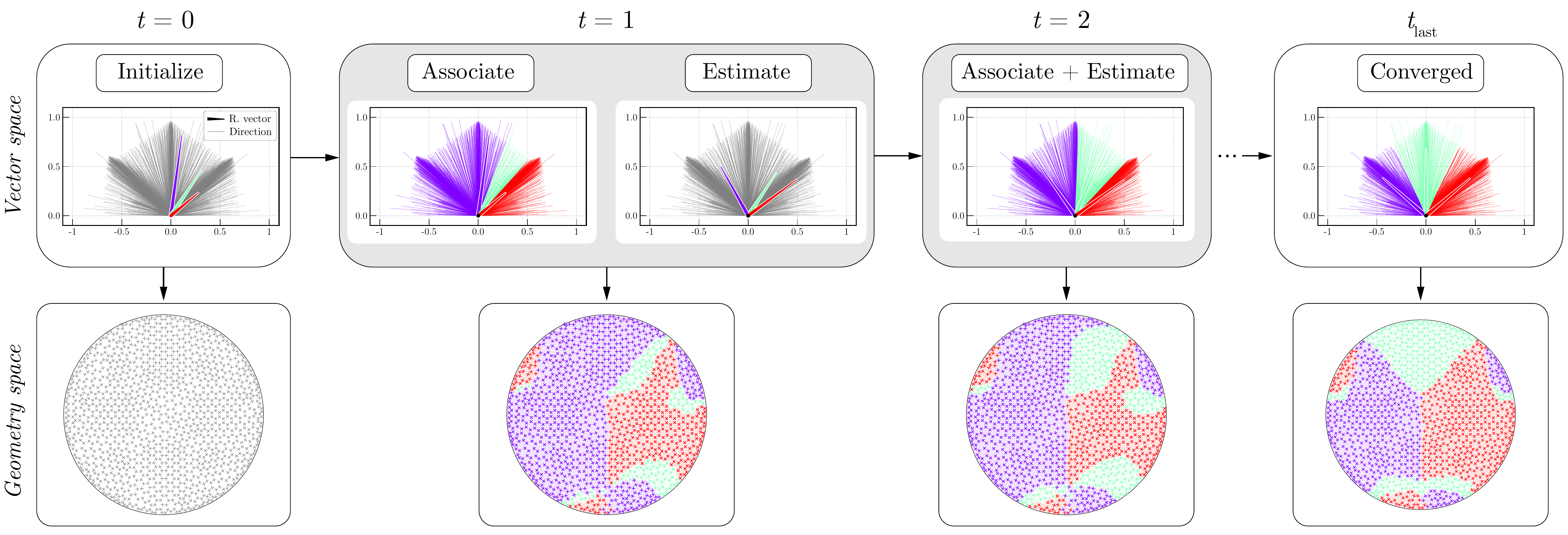}
    \caption{
        The directional clustering algorithm partitions a stress field iteratively in vector space with spherical $k$-means.
        The algorithm starts from an initial guess of the cluster representative vectors at $t=0$.
        At every step $t\geq 1$, it associates principal directions with their closest representative and then re-estimates the representatives.
        The process converges at $t_{\text{last}}$, when the error plateaus, and the clusters are mapped to regions in geometry space.
    }\label{fig:kmeans}
\end{figure*}

Hence, given a small number $k$ of clusters, we look for the representative vectors $\centroid_j$ that minimize an error function $\error$ given by the distance between every $\stressdirection_i$ and its closest $\centroid_j$:
\begin{equation}
    \min_{\centroid_1,\ldots,\centroid_k}
    \error
    =
    \frac{1}{n}
    \sum_{j=1}^k\sum_{\stressdirection_i\in\cluster_j}
    \cosinedistance(\stressdirection_i,\centroid_j)
\end{equation}
This optimization problem can be solved using spherical $k$-means clustering~\cite{dhillon_conceptdecompositionslarge_2001,hornik_sphericalmeansclustering_2012}, a variant of $k$-means that uses cosine distance as the similarity metric $\cosinedistance$ rather than Euclidean proximity.
As a classic unsupervised learning algorithm, $k$-means finds a locally optimal partition of unlabeled data by minimizing dissimilarity between each data point and the cluster representatives.
Its wide application range encompasses image compression, document clustering, and word embeddings for machine learning.
Here, the data points are the principal stress directions, and we apply spherical $k$-means to simplify a vector field.
After initialization, $k$-means alternates between association and estimation stages over several time steps $t$ until convergence (see Figure~\ref{fig:kmeans}).

\subsubsection{Initialization}

A first guess for the $k$ representative vectors $\centroid_j$ is required to bootstrap the clustering of a principal stress field at $t=0$.
For simplicity, we pick stress vectors in the field at random as the starting candidates.
We then update these candidates according to their distance to the other principal directions.

\subsubsection{Cosine distance}

We employ the cosine distance as the metric that quantifies the directional similarity between every principal direction $\stressdirection_i$ and each representative vector $\centroid_j$,
\begin{equation}\label{eq:cosine_distance}
    \cosinedistance(\stressdirection_i,\centroid_j)
    = 
    1
    -
    \frac{\stressdirection_i^\top\centroid_j}
    {\norm{\stressdirection_i}\,\norm{\centroid_j}}
\end{equation}
where $\norm{\cdot}$ indicates a vector's norm.
The cosine distance is bounded between zero and two: vectors pointing in the same direction have zero distance, whereas vectors pointing in opposite directions are maximally apart.
Typically, $k$-means measures similarity using Euclidean distance.
Here, that would instead segregate the field by magnitude into low and high stress regions and ignore orientation.
Using cosine distance overcomes this limitation by splitting the stress field \textit{directionally}.

\subsubsection{Cluster association}

Given fixed cluster representative vectors $\centroid_j$, the stress field is partitioned by assigning each stress direction $\stressdirection_i$ to the cluster with the smallest cosine distance:
\begin{equation}
    a_i
    =
    \argmin_j
    \cosinedistance(\stressdirection_i,\centroid_j)
\end{equation}
The assignment index $a_i$ links the $i$-th direction to the closest cluster $\cluster_j$. We then use these assignments to generate new representative vectors.

\subsubsection{Representative vector estimation}

A representative vector must be informative of the principal stress directions in a cluster.
Therefore, we update every such vector $\centroid_j$ to reflect the associations computed in the preceding step.
To update $\centroid_j$, we average the directions $\stressdirection_i$ assigned to a given cluster $\cluster_j$,
\begin{equation}
    \centroid_j
    =
    \frac{1}{|\cluster_j|}
    \sum_{\stressdirection_i\in\cluster_j}\stressdirection_i
\end{equation}
where $|\cdot|$ denotes the number of elements in a cluster, and $\stressdirection_i\in\cluster_j$ if $a_i=j$.
This update replaces each $\centroid_j$ with the mean of its assigned directions, reducing within-cluster dissimilarity.
Note that we average the unnormalized directions to infuse information about the stress magnitudes into the clustering process.

\subsubsection{Clustered stress field}

Clustering converges when the error $\error$ between two consecutive steps $t$ stops changing.
The vectors in the clustered field result from substituting each principal stress direction with the representative vector $\centroid_j$ it is linked to in the last step $t_{\text{last}}$.
The input stress field is hence described by just $k$ vectors as intended.
These clusters are then mapped back onto the design domain to trace a beam layout.

\subsection{Layout generation}\label{sec:layouts}

In our setup, clustering occurs in \textit{vector space} and produces $k$ separate groups of principal stress directions.
These directions are nevertheless sampled from the discretized design domain; that is, from \textit{geometry space}.
During clustering, both spaces are decoupled, and the final clusters are propagated into the domain once clustering finishes.
As a result, each cluster may map to several regions on the design domain, where each region is generated as the hull of the points from which the stress directions in a given cluster were sampled.
The size of a region, however, might be smaller than the minimum spacing between any two beams and thus render the resulting layout difficult to build.
We mitigate this issue by merging regions whose area is smaller than a specified percentage of the domain area into the largest neighboring region.
This operation might increase the approximation error, but it enhances buildability.

Once the cluster regions are defined, we generate modular beam layouts by numerically integrating an orthogonal grid per region, orienting it with the cluster representative vector, and trimming it with the region's boundary.
The boundary of each region sets the overall shape of a beam module.
The cluster representative vector prescribes the orientation of each region.
A key advantage of first simplifying a principal stress field and then computing the layout is that the output layout will consist of straight segments that intersect perpendicularly everywhere except at the interfaces between modules.
Additionally, this approach offers design flexibility since one can adjust the grid's spacing and relative position while respecting the cluster's direction.
These parameters can be tuned to ensure beam continuity across adjacent modules or to meet fabrication constraints that depend on a specific construction system.


\section{Case study}\label{sec:case_study}

In this section, we demonstrate the effectiveness of the proposed approach by designing a beam network realized as a flat timber lattice covering an auditorium.
To that end, we revisit the roof authored by Hans-Dieter Hecker in 1968 (Figure~\ref{fig:precedents:hecker}).
This is a historical concrete waffle slab with ribs following the principal stress directions.
We reinterpret it through the lens of Nervi's fabrication rationality by applying a new material logic attuned to today's environmental imperative.

The design domain of this structure has a circular boundary on plan with a diameter of 24 meters.
It sits on two curved walls on the north side and on a single column on the south side, as per Figure~\ref{fig:pipeline}.
The mix of point and line supports offers a challenging configuration of boundary conditions to test our method, in addition to rendering a structure with just one axis of symmetry.
We discretize the domain into a mesh of $n=1318$ triangular shell elements of uniform thickness, assign an isotropic material model, and apply a unit pressure load $q$ in the direction of gravity.
After simulating the structure with finite element analysis, we extract the first principal stress direction at each element centroid on the outermost fiber.
This is the location along the element thickness where bending stresses are largest and thus most critical for the structure's load-bearing capacity.

\newcommand{\heckertrimLR}{1cm} 

\begin{figure}[ht!]
  \centering
  \begin{subfigure}[b]{\textwidth}
    \begin{subfigure}[b]{\textwidth}
      \centering
      \begin{subfigure}[b]{0.19\textwidth}
        \caption*{$k=1$}
        \includegraphics[width=\textwidth]{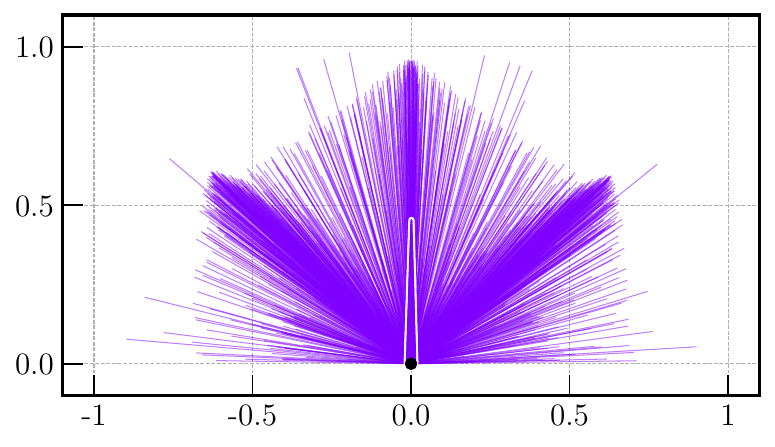}
      \end{subfigure}
      \begin{subfigure}[b]{0.19\textwidth}
        \caption*{$k=2$}
        \includegraphics[width=\textwidth]{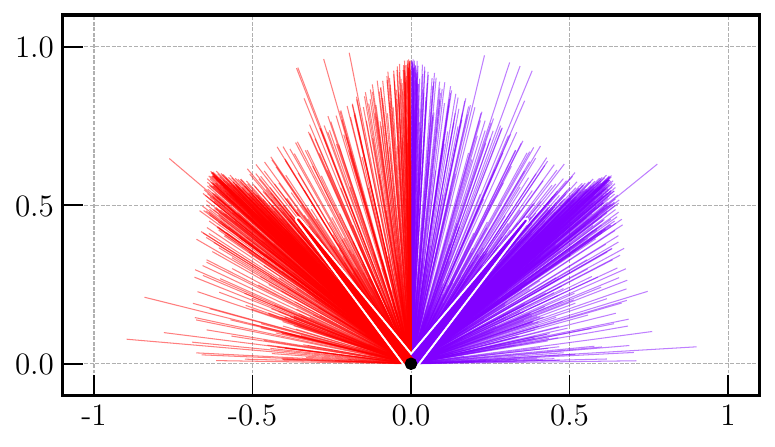}
      \end{subfigure}
      \begin{subfigure}[b]{0.19\textwidth}
        \caption*{$k=3$}
        \includegraphics[width=\textwidth]{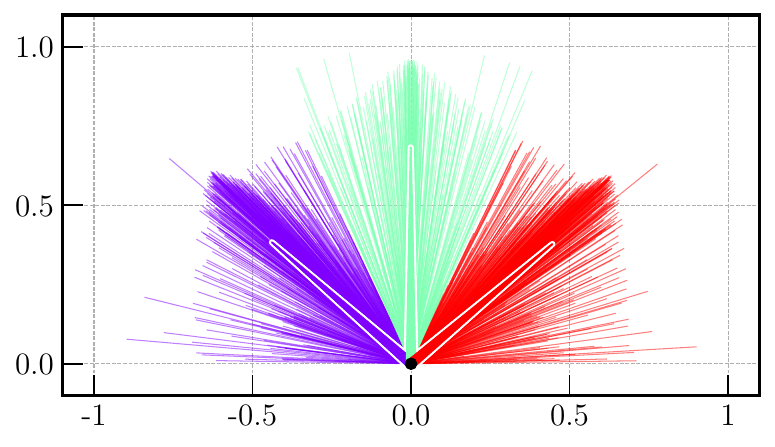}
      \end{subfigure}
      \begin{subfigure}[b]{0.19\textwidth}
        \caption*{$k=4$}
        \includegraphics[width=\textwidth]{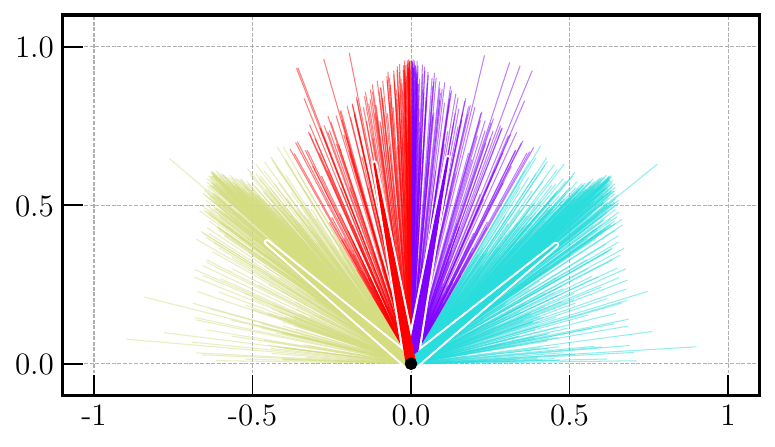}
      \end{subfigure}
      \begin{subfigure}[b]{0.19\textwidth}
        \caption*{$k=5$}
        \includegraphics[width=\textwidth]{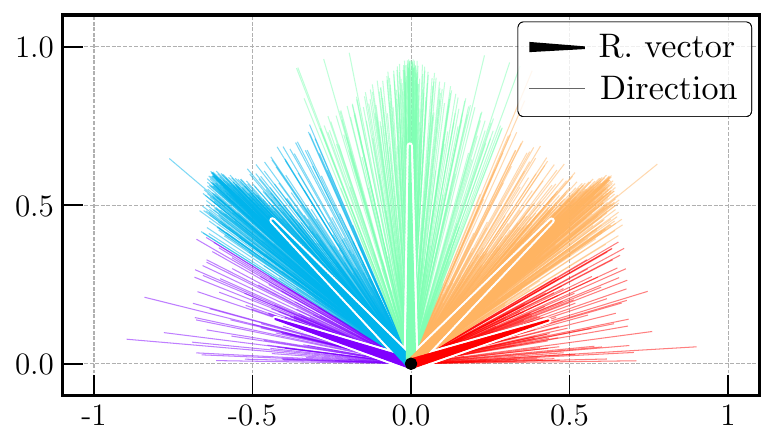}
      \end{subfigure}
    \end{subfigure}
    \begin{subfigure}[b]{\textwidth}
      \centering            
      \begin{subfigure}[b]{0.19\textwidth}
        \includegraphics[width=\textwidth,trim={{\heckertrimLR} 0 {\heckertrimLR} 0},clip]{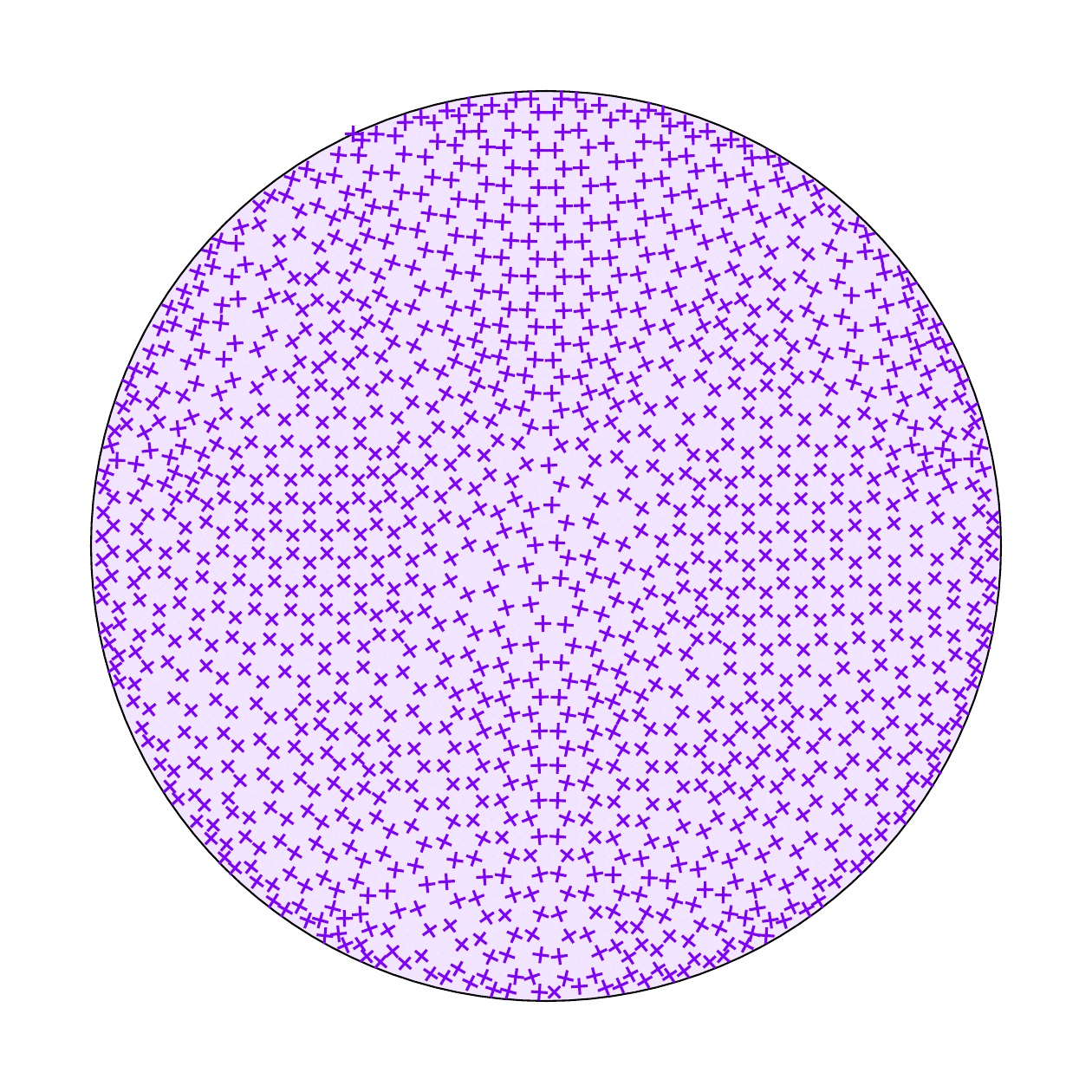}
      \end{subfigure}
      \begin{subfigure}[b]{0.19\textwidth}
        \includegraphics[width=\textwidth,trim={{\heckertrimLR} 0 {\heckertrimLR} 0},clip]{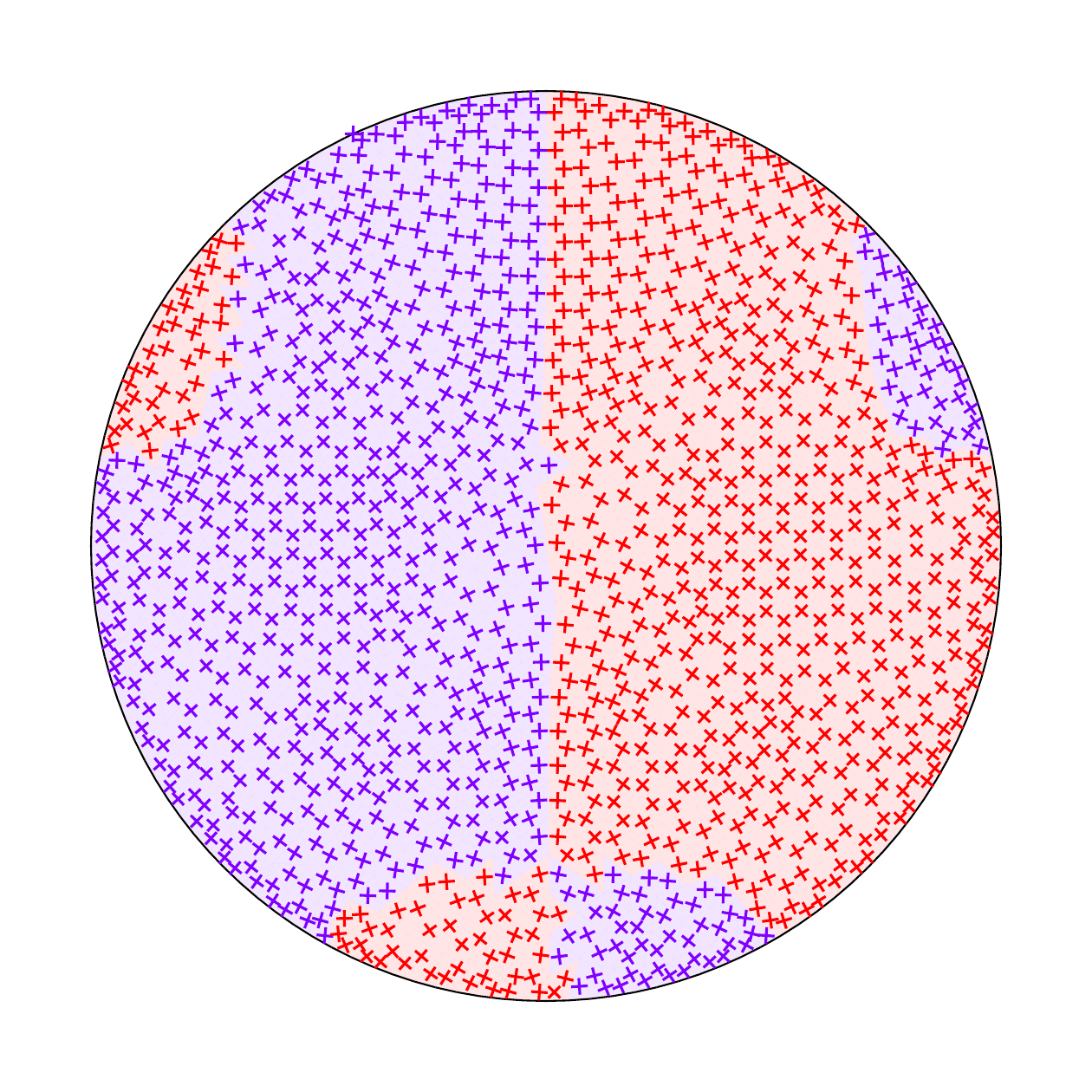}
      \end{subfigure}
      \begin{subfigure}[b]{0.19\textwidth}
        \includegraphics[width=\textwidth,trim={{\heckertrimLR} 0 {\heckertrimLR} 0},clip]{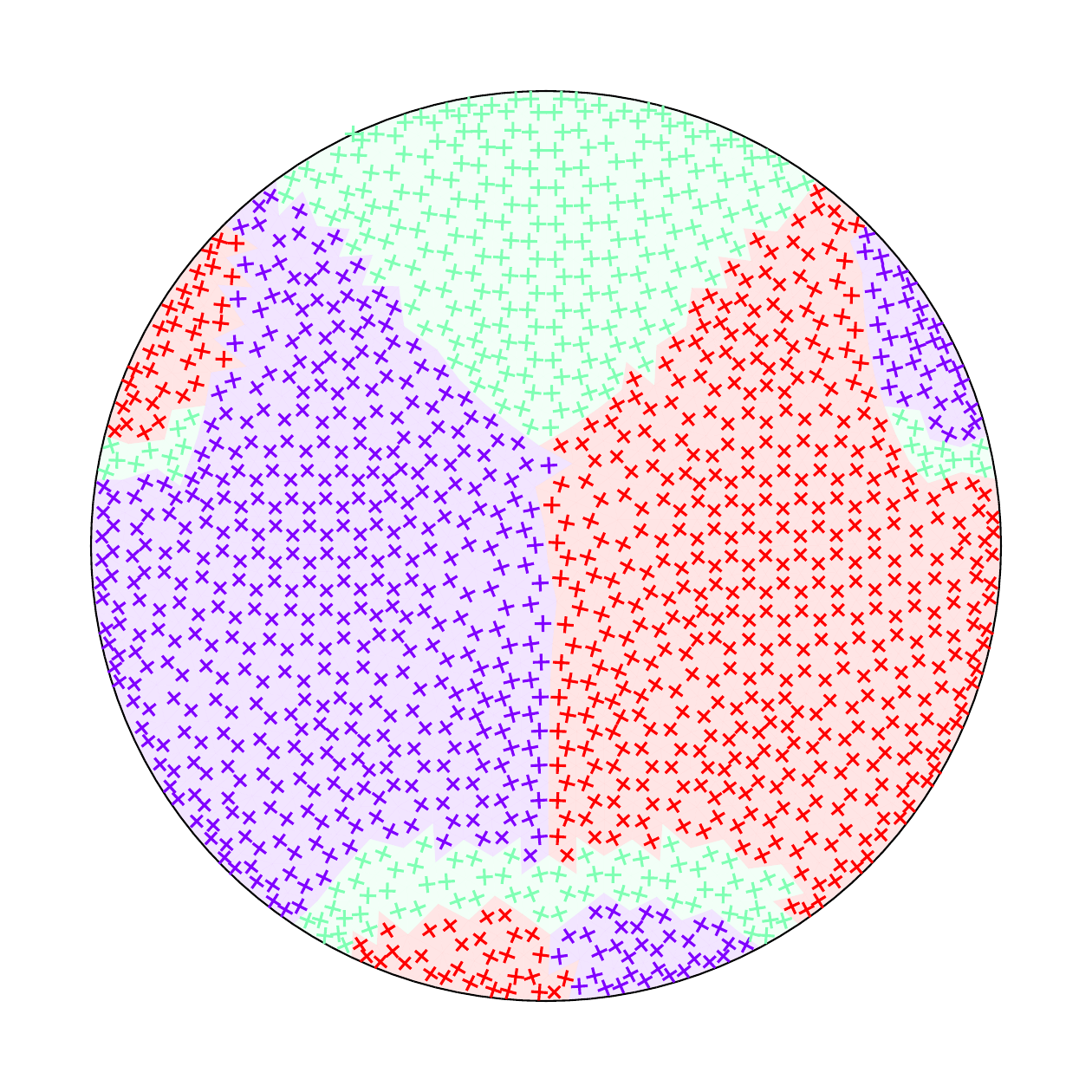}
      \end{subfigure}
      \begin{subfigure}[b]{0.19\textwidth}
        \includegraphics[width=\textwidth,trim={{\heckertrimLR} 0 {\heckertrimLR} 0},clip]{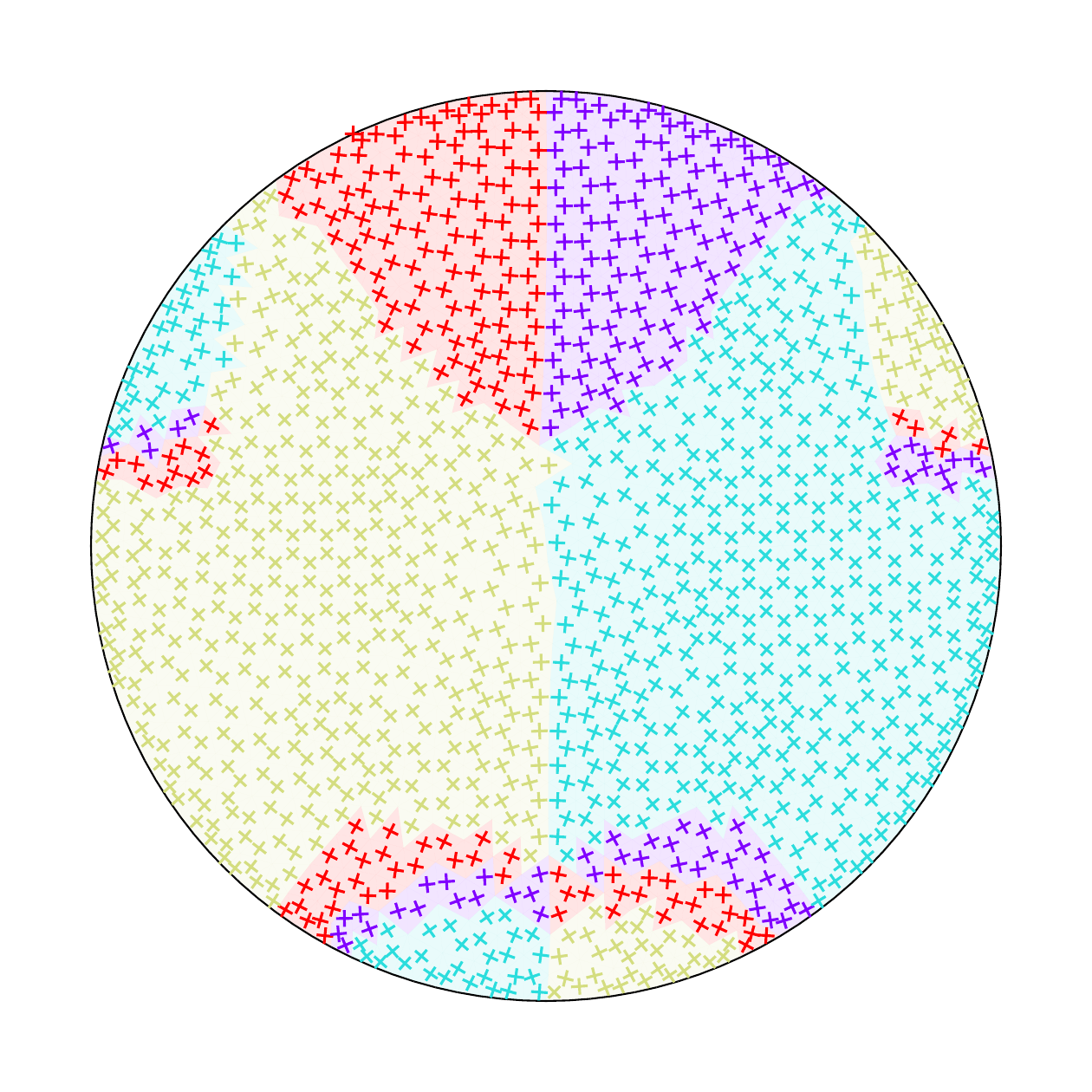}
      \end{subfigure}
      \begin{subfigure}[b]{0.19\textwidth}
        \includegraphics[width=\textwidth,trim={{\heckertrimLR} 0 {\heckertrimLR} 0},clip]{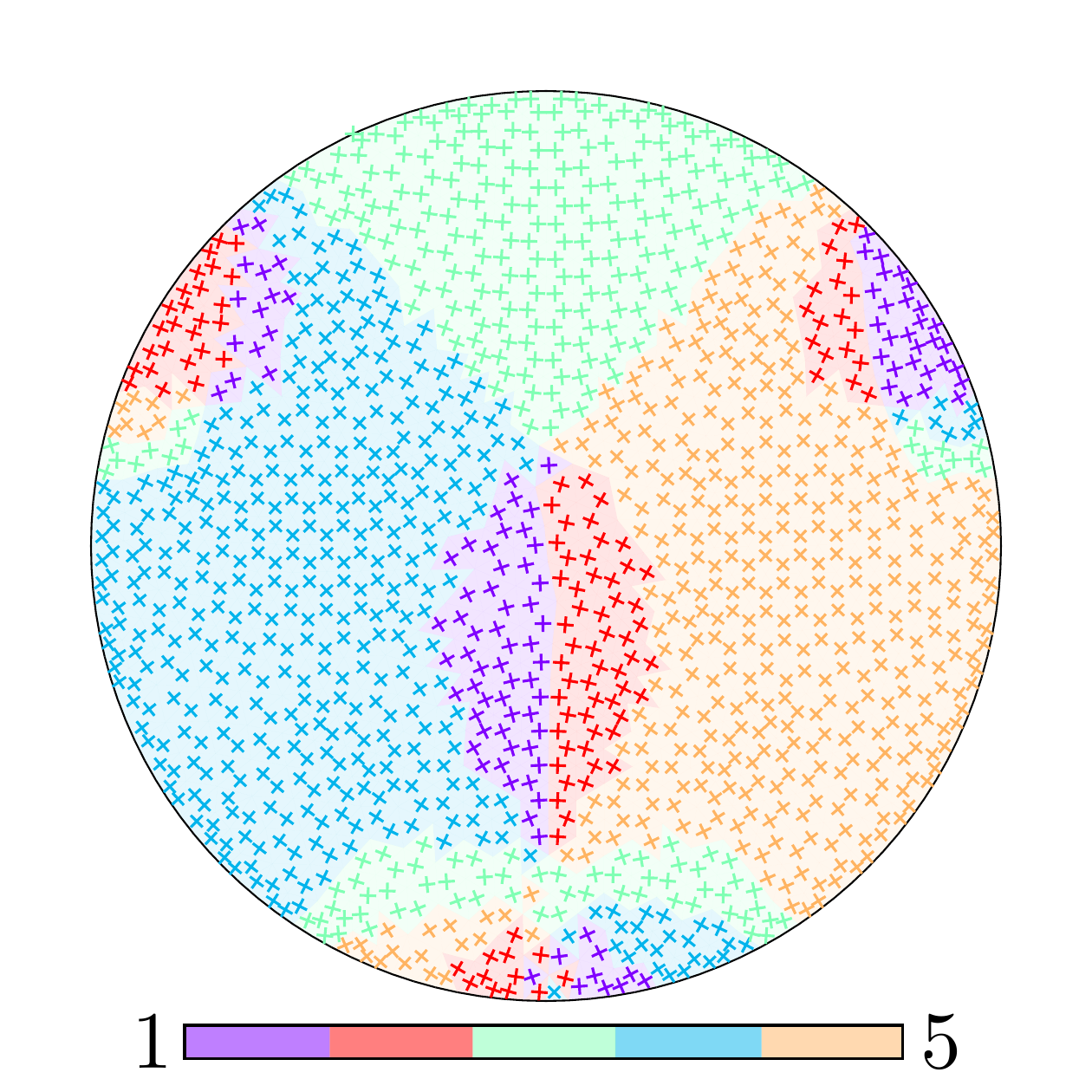}
      \end{subfigure}
    \end{subfigure}
  \caption{Directional clusters}\label{fig:hecker:clusters}  
  \end{subfigure}
  \begin{subfigure}[b]{\textwidth}
      \centering
      \begin{subfigure}[b]{0.19\textwidth}
        \centering
        \includegraphics[width=\textwidth,trim={{\heckertrimLR} 0 {\heckertrimLR} 0},clip]{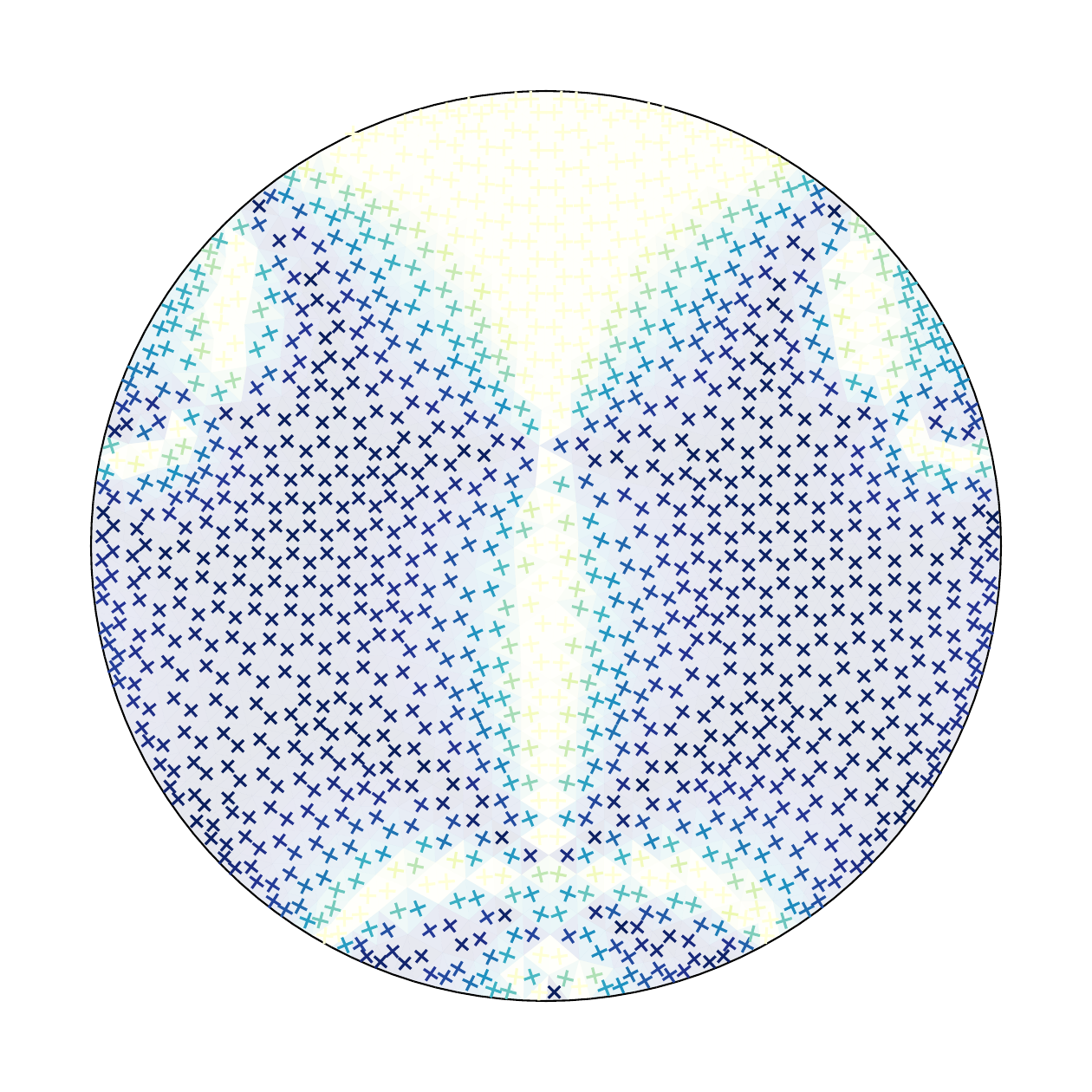}
        \vspace*{-7mm}
        \caption*{$\error=29.1$}
      \end{subfigure}
      \begin{subfigure}[b]{0.19\textwidth}
        \centering
        \includegraphics[width=\textwidth,trim={{\heckertrimLR} 0 {\heckertrimLR} 0},clip]{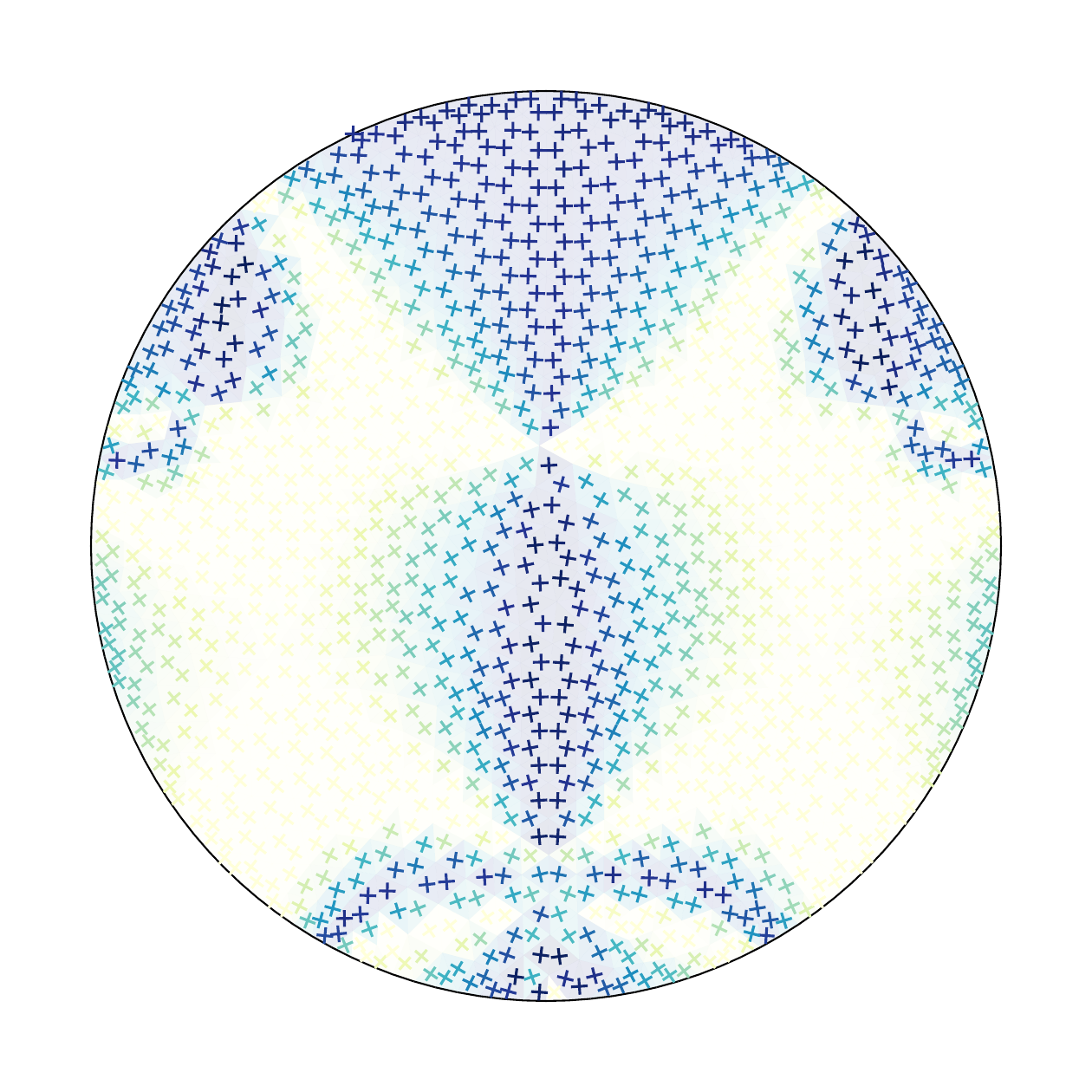}
        \vspace{-7mm}
        \caption*{$\error=7.0$}
      \end{subfigure}
      \begin{subfigure}[b]{0.19\textwidth}
        \centering
        \includegraphics[width=\textwidth,trim={{\heckertrimLR} 0 {\heckertrimLR} 0},clip]{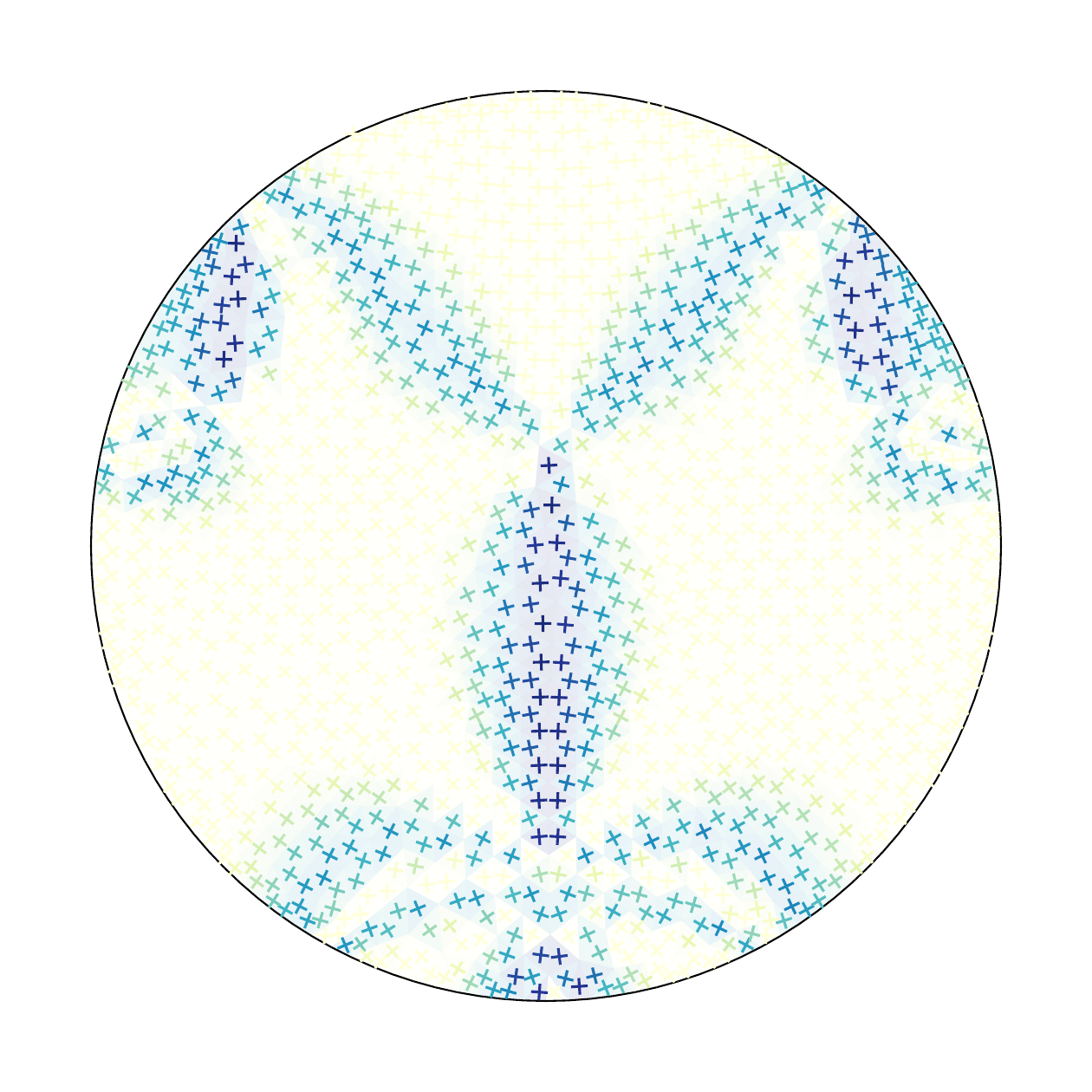}
        \vspace*{-7mm}
        \caption*{$\error=2.8$}
      \end{subfigure}
      \begin{subfigure}[b]{0.19\textwidth}
        \centering
        \includegraphics[width=\textwidth,trim={{\heckertrimLR} 0 {\heckertrimLR} 0},clip]{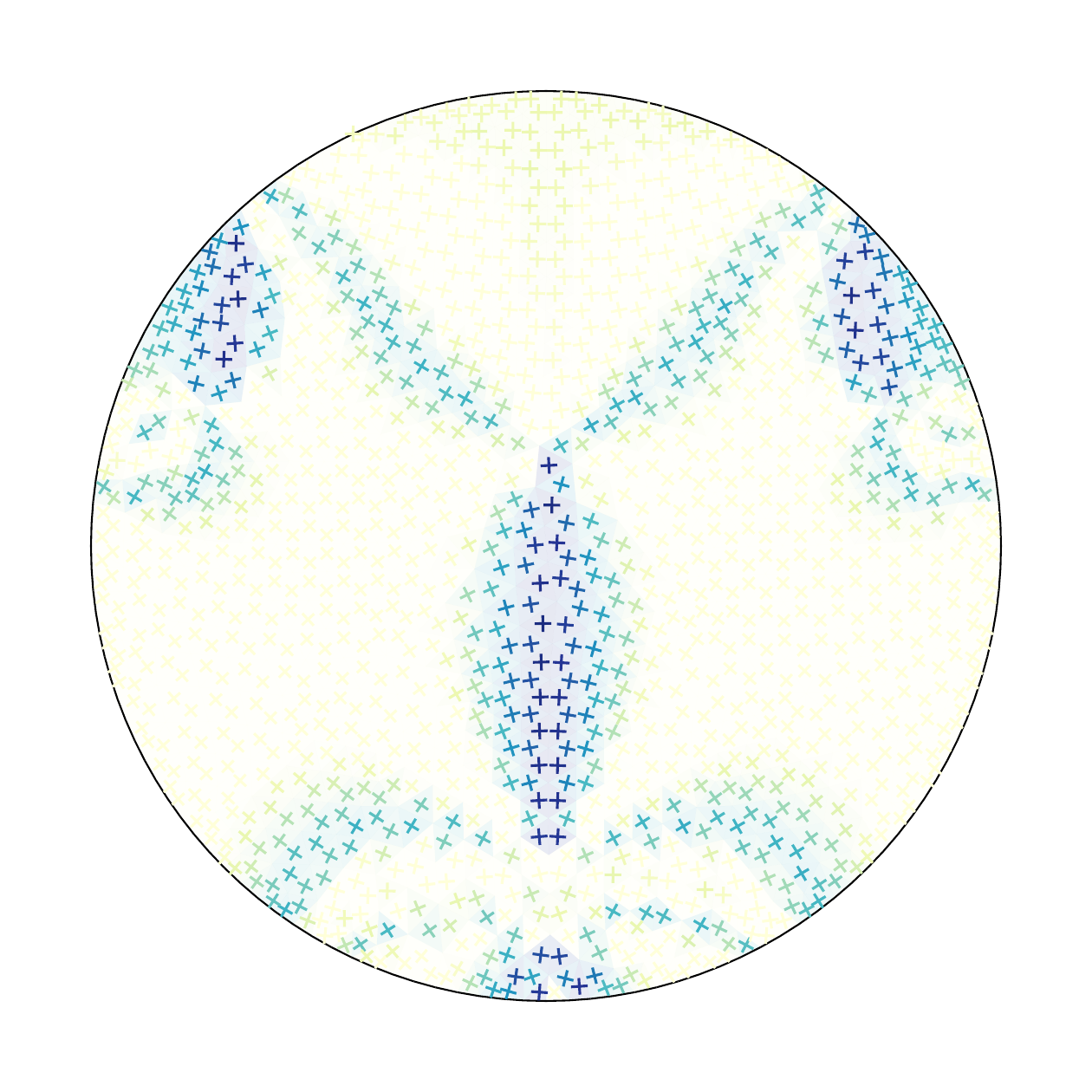}
        \vspace*{-7mm}
        \caption*{$\error=2.3$}
      \end{subfigure}
      \begin{subfigure}[b]{0.19\textwidth}
        \centering
        \includegraphics[width=\textwidth,trim={{\heckertrimLR} 0 {\heckertrimLR} 0},clip]{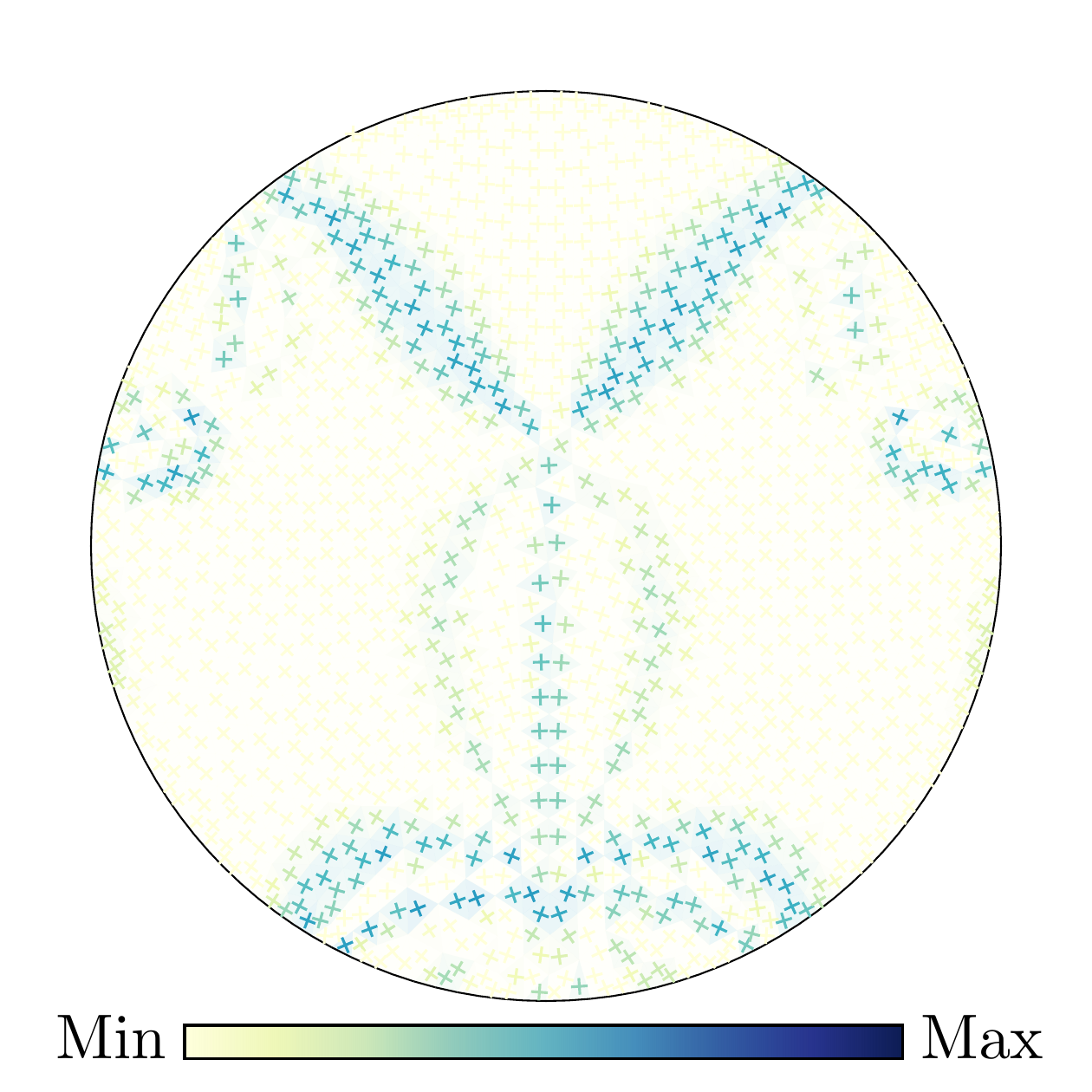}
        \vspace*{-7mm}
        \caption*{$\error=1.6$}
      \end{subfigure}
    \caption{Clustering error $[\times 10^{-2}]$}\label{fig:hecker:errors}
  \end{subfigure}
  \begin{subfigure}[b]{\textwidth}
      \centering
      \begin{subfigure}[b]{0.19\textwidth}
        \includegraphics[width=\textwidth,trim={{\heckertrimLR} 0 {\heckertrimLR} 0},clip]{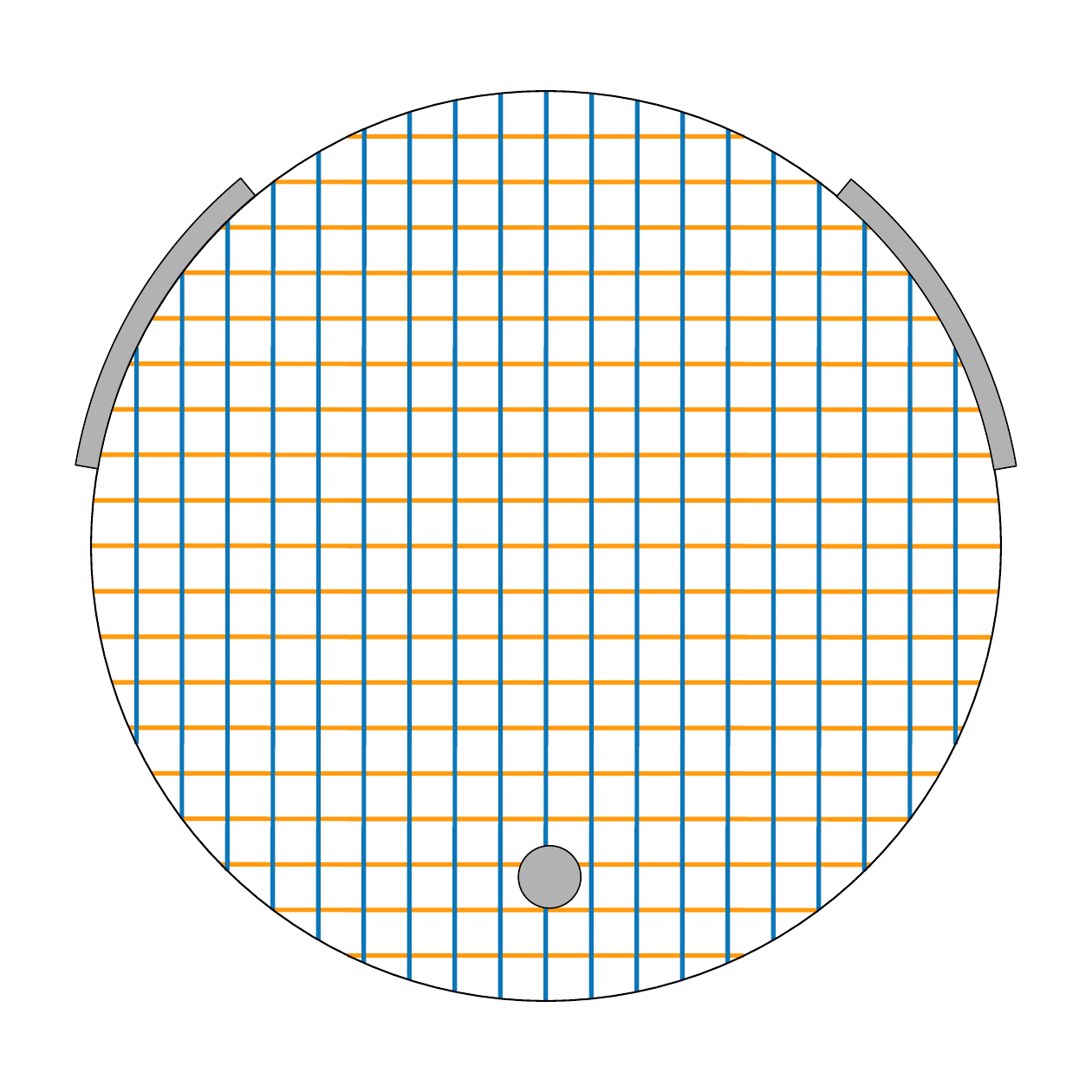}
      \end{subfigure}
      \begin{subfigure}[b]{0.19\textwidth}
        \includegraphics[width=\textwidth,trim={{\heckertrimLR} 0 {\heckertrimLR} 0},clip]{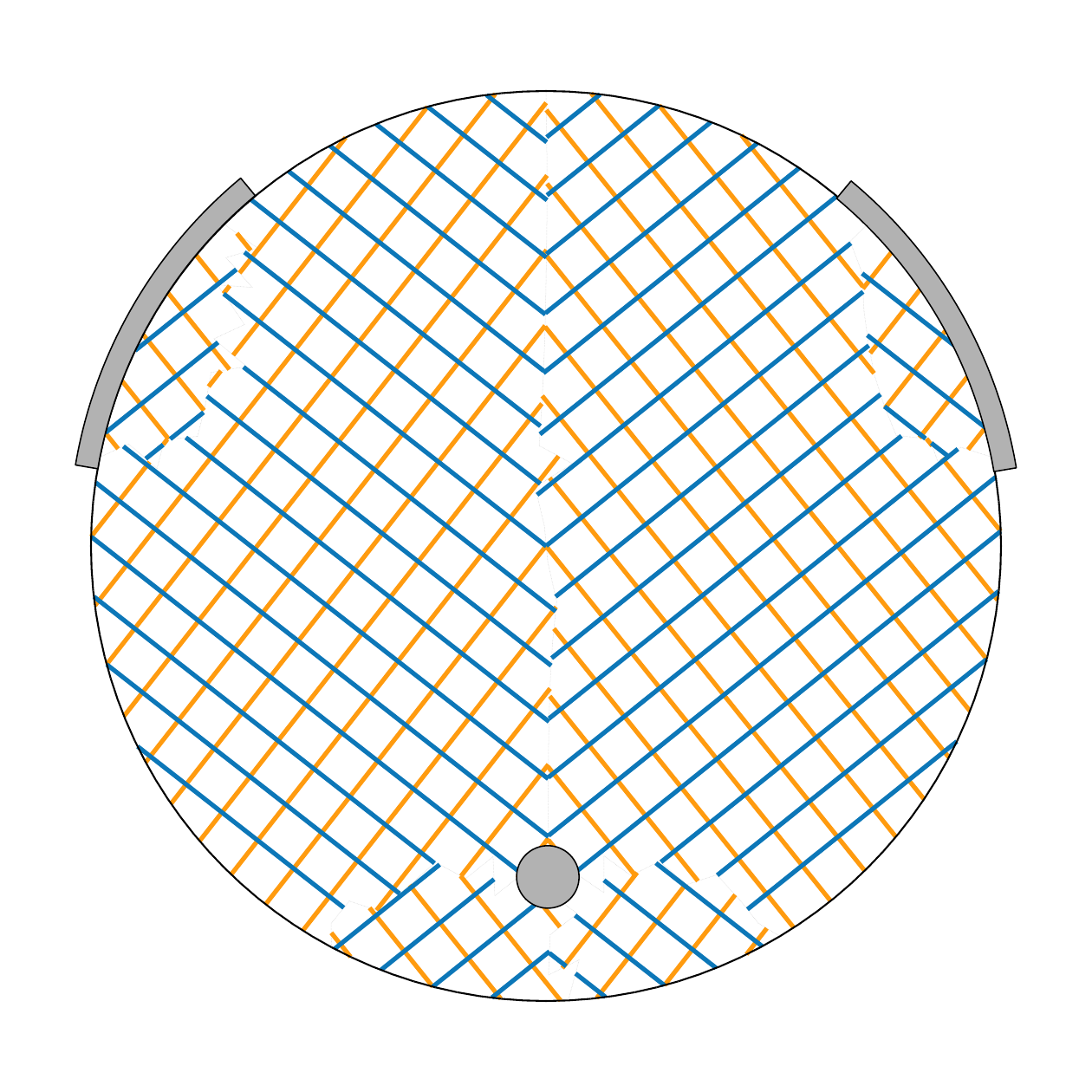}
      \end{subfigure}
      \begin{subfigure}[b]{0.19\textwidth}
        \includegraphics[width=\textwidth,trim={{\heckertrimLR} 0 {\heckertrimLR} 0},clip]{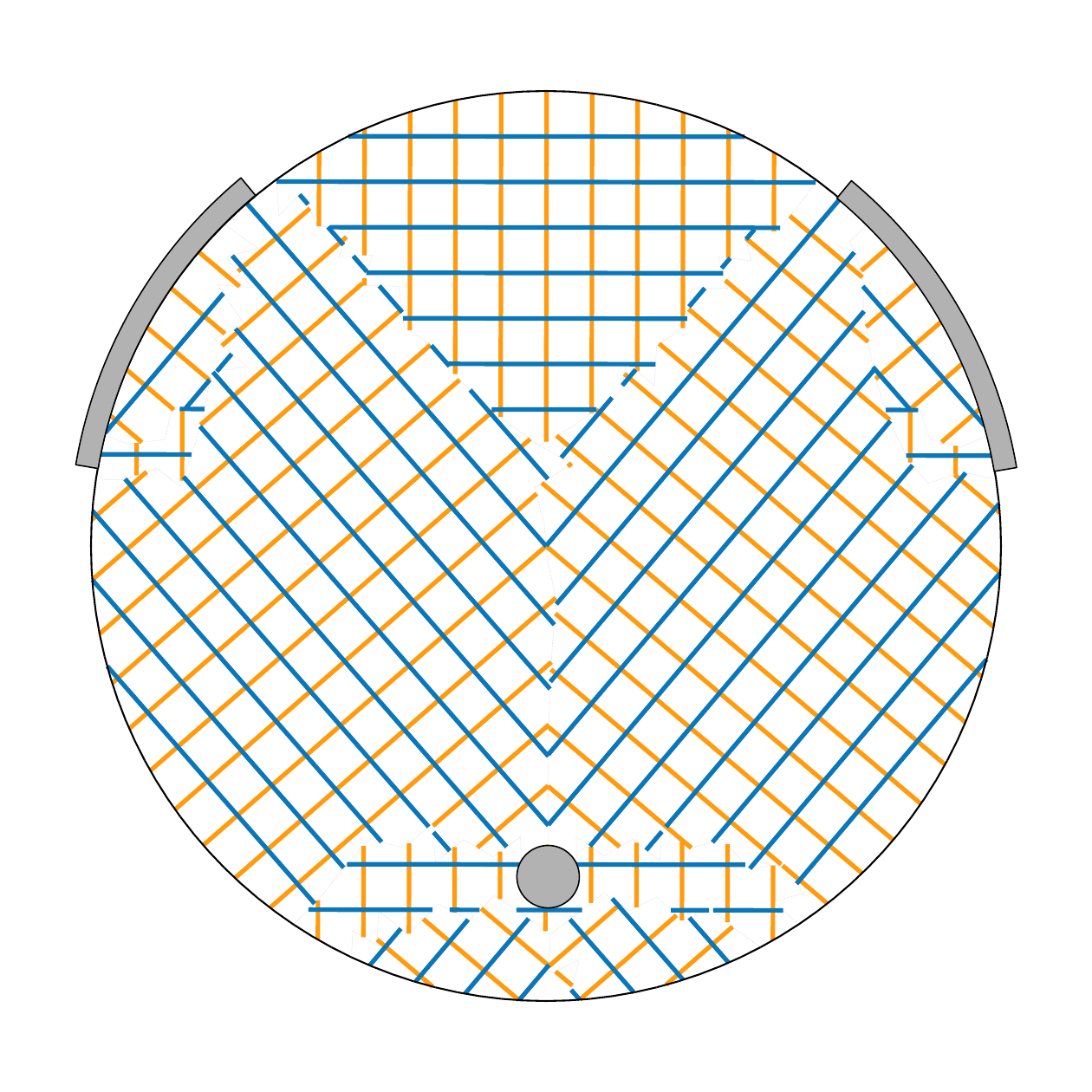}
      \end{subfigure}
      \begin{subfigure}[b]{0.19\textwidth}
        \includegraphics[width=\textwidth,trim={{\heckertrimLR} 0 {\heckertrimLR} 0},clip]{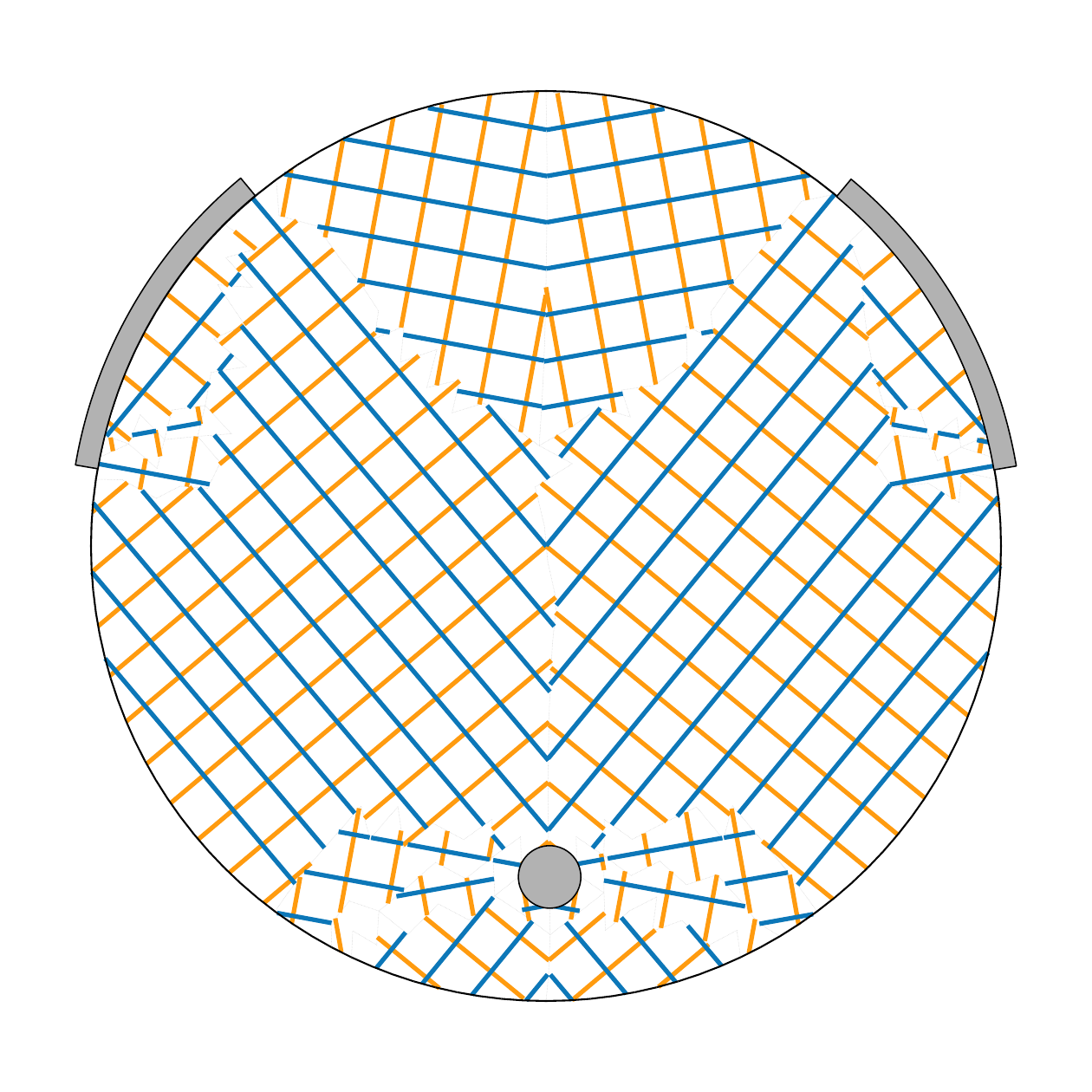}
      \end{subfigure}
      \begin{subfigure}[b]{0.19\textwidth}
        \includegraphics[width=\textwidth,trim={{\heckertrimLR} 0 {\heckertrimLR} 0},clip]{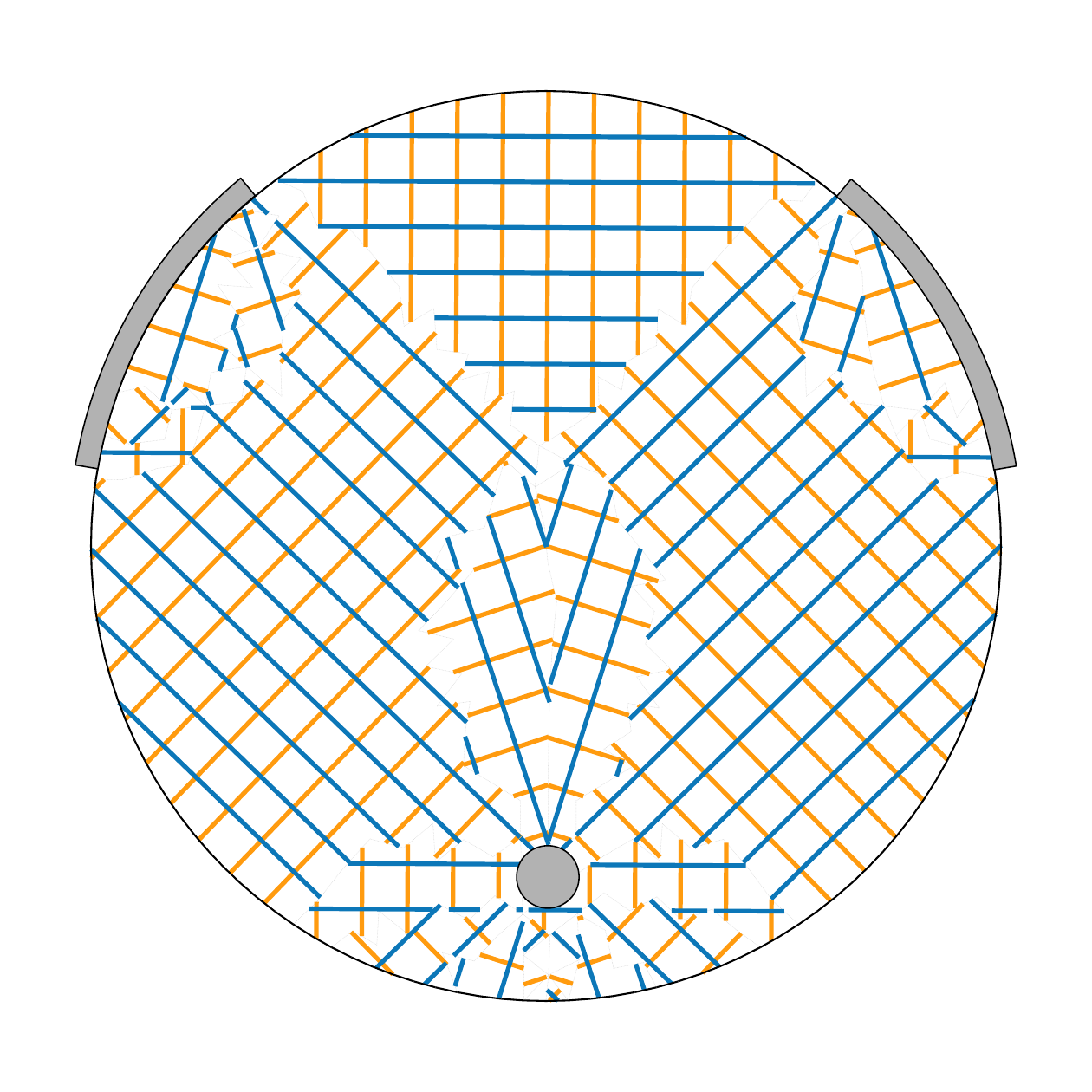}
      \end{subfigure}
  \caption{Modular layouts}\label{fig:hecker:grids}
  \end{subfigure}
\caption{Clustering behavior for increasing $k$.
The results are organized column-wise.
In vector space, the first principal stress directions are displayed as a fan of lines around the origin, whereas the clustered regions are mapped onto the design domain in geometry space.
The errors and beam layouts that ensue for each case are presented thereafter, matching the regions on the domain.
Utilizing more clusters reduces the alignment error.
}\label{fig:hecker}
\end{figure}

\subsection{Clustering for layout generation}

We first examine the effect that varying $k$ has on cluster shape and distribution.
Figure~\ref{fig:hecker:clusters} illustrates this progression between $k=1$ and $k=5$ in vector space and geometry space.
In vector space, the stress field is partitioned symmetrically into non-overlapping clusters for all $k$.
However, the cluster widths vary, and the representative vectors are not mere cluster bisectors.
This asymmetry arises because clustering is mainly driven by element density to minimize the error.
The principal directions are unevenly distributed around the origin, and our approach responds to such anisotropy by adapting cluster widths.
In geometry space, the emerging distribution of regions is in agreement with the symmetry of the structure and the stress field.
The solution for $k=1$ corresponds to a single orthogonal grid aligned north to south.
At larger $k$, each cluster produces at least two disjoint regions, and most of this fragmentation occurs near the supports where the principal directions fluctuate rapidly.

The beam layouts resulting from these regions are presented in Figure~\ref{fig:hecker:grids}.
They are composed of uniformly spaced grid patches delimited by the boundary of the clustered regions on the structure.
Following the clustering behavior in geometry space, the layout evolves into a piecewise linear approximation of the network of principal stress lines for this problem as $k$ increases (see Figure~\ref{fig:pipeline}).
This process is most evident on the concentric circles incident to the column support, which are progressively refined as more regions are added to the domain.

\subsection{Approximation error}

Next, we investigate the quality of the alignment between the input and the clustered stress field based on the error rate.
Most of the approximation error concentrates at the interface between clusters in the structure.
The angular distortion is low within each cluster by comparison, as Figure~\ref{fig:hecker:errors} shows.
We observe that the error decreases monotonically as the number of clusters increases.
Setting $k=1$ yields the poorest approximation, but the error drops drastically:~tenfold at $k=3$ and eighteenfold at $k=5$.
The largest improvement relative to the single-grid case occurs between $k=1$ and $k=2$ at 75.9\%, and it increases to 90.4\% at $k=3$.
Adding more clusters only produces marginal enhancements that should reach zero when $k=n$.
Given this convergence behavior, we pick the solution for $k=3$ as the starting point for design.
The clustered field, however, consists of ten distinct regions of varying size on the domain (Figure~\ref{fig:hecker:clusters}).
To minimize discontinuities along beams, we further compress it by combining regions with areas smaller than 5\% of the domain area with their neighbors.
Merging regions increases the error by a factor of 1.4 relative to the uncombined version, but it reduces the region count from ten to four and likewise the number of complex nodes by diminishing region interfaces (Figure~\ref{fig:merging}).

\newcommand{\heckertrimLRLR}{1cm}  

\begin{figure}[t!]
    \centering
    \begin{subfigure}[b]{0.19\textwidth} 
        \includegraphics[trim={{\heckertrimLRLR} 0 {\heckertrimLRLR} 1cm},clip,width=\textwidth]{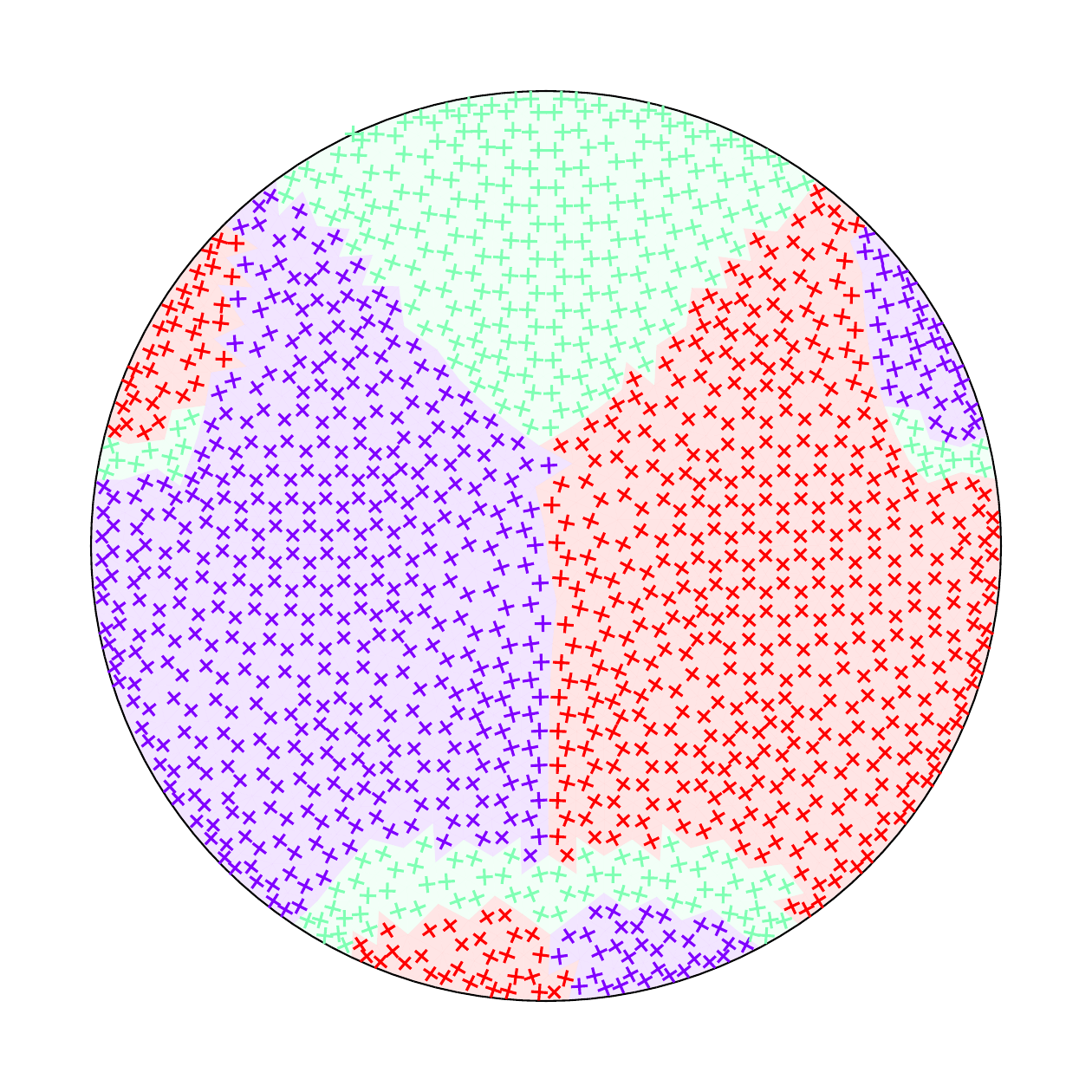}
        \caption*{Regions}
    \end{subfigure}
    \hfill
    \begin{subfigure}[b]{0.19\textwidth}
        \includegraphics[trim={{\heckertrimLRLR} 0 {\heckertrimLRLR} 1cm},clip,width=\textwidth]{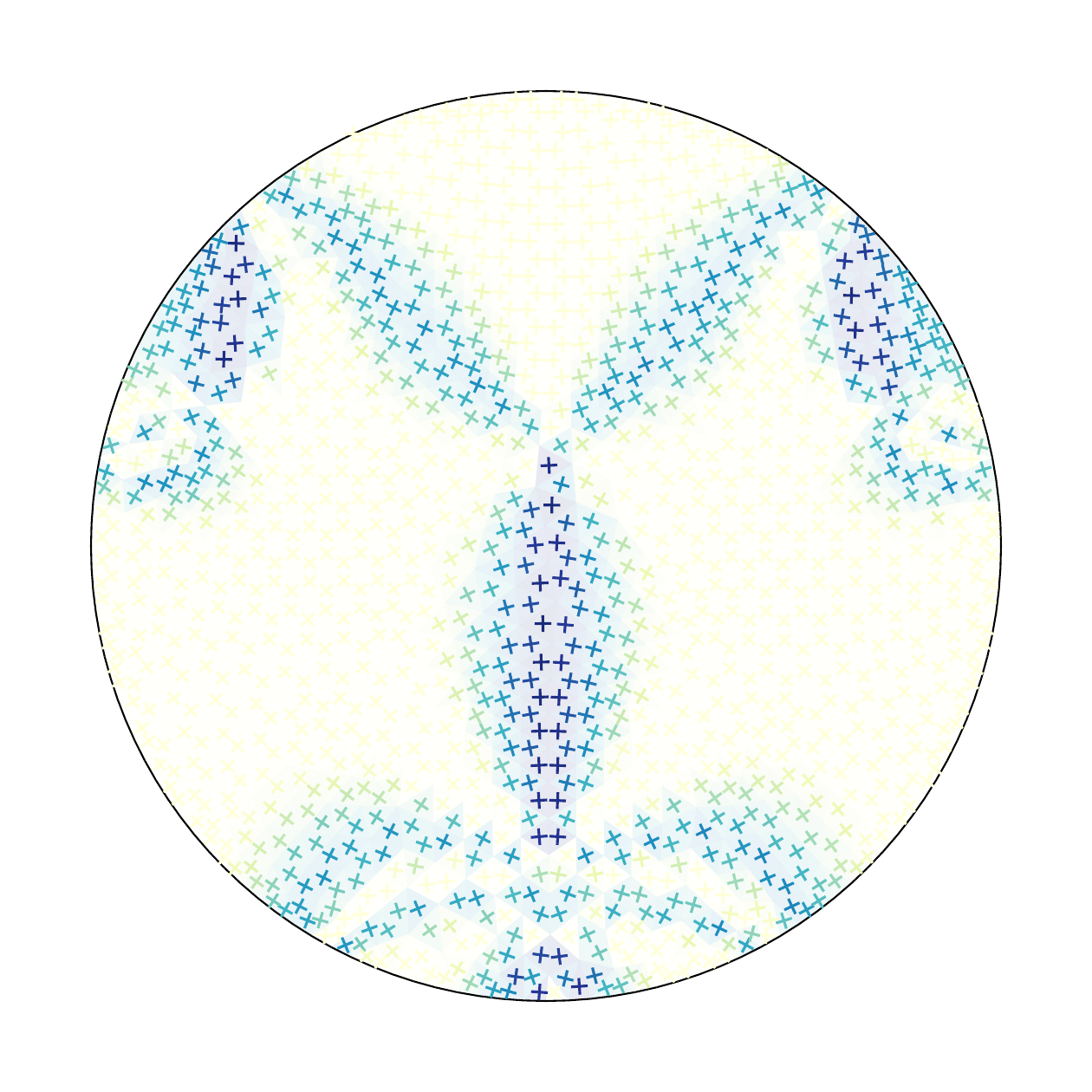}
        \caption*{$\error=2.8$}
    \end{subfigure}
    \begin{subfigure}[b]{0.19\textwidth}
        \includegraphics[trim={{\heckertrimLRLR} 0 {\heckertrimLRLR} 1cm},clip,width=\textwidth]{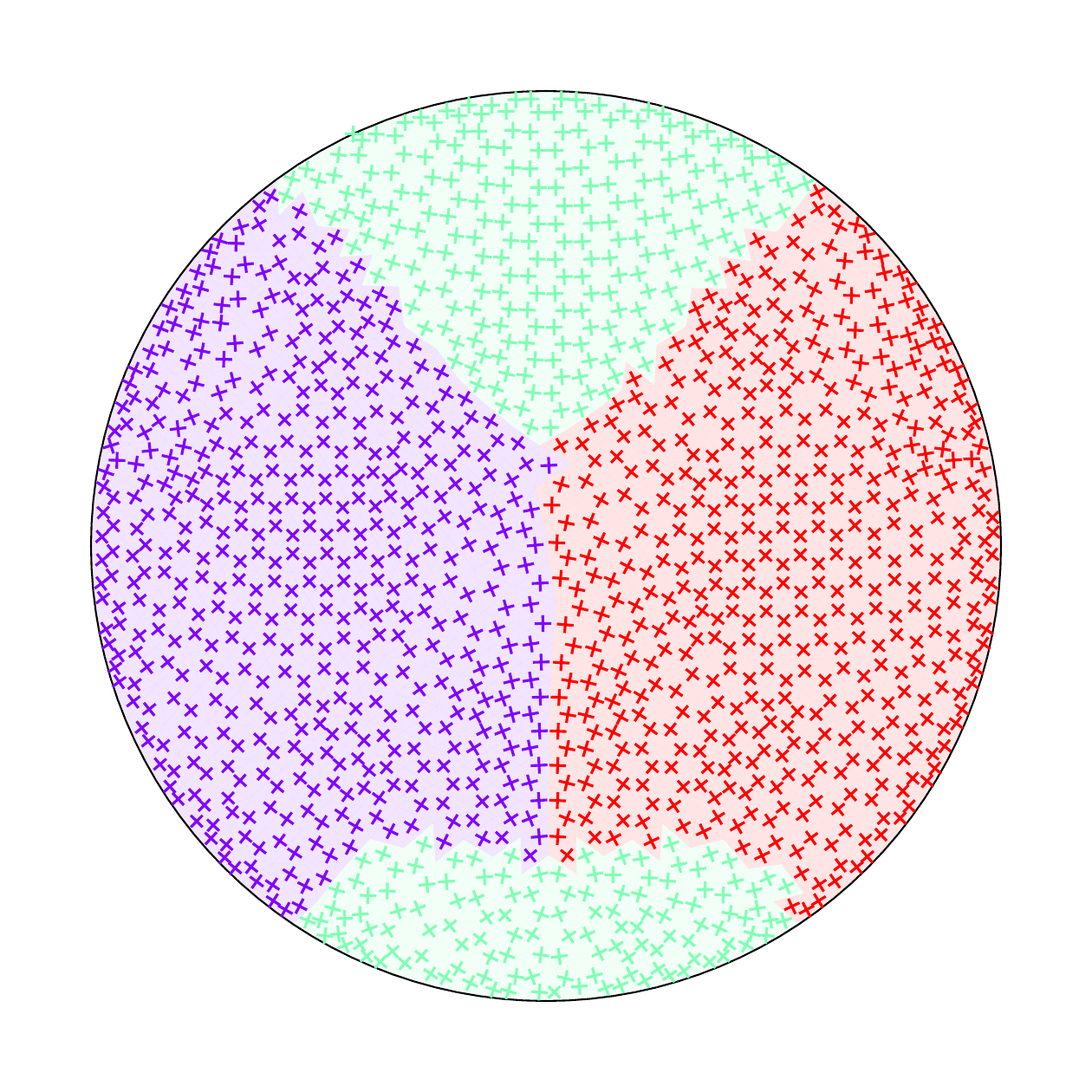}
        \caption*{Merged regions}
    \end{subfigure}
    \hfill
    \begin{subfigure}[b]{0.19\textwidth}
        \includegraphics[trim={{\heckertrimLRLR} 0 {\heckertrimLRLR} 1cm},clip,width=\textwidth]{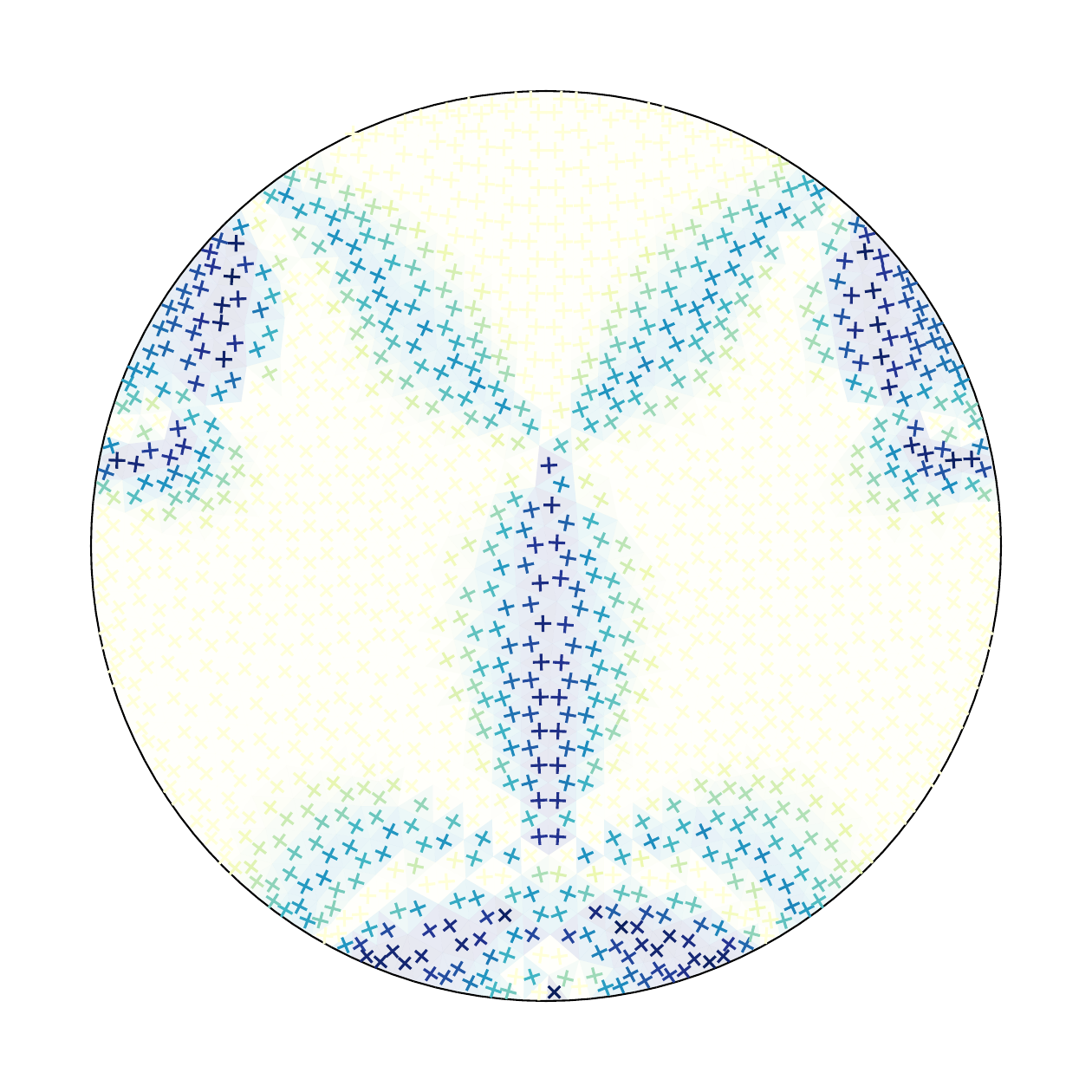}
        \caption*{$\error=3.8$}
    \end{subfigure}
    \hfill
    \begin{subfigure}[b]{0.19\textwidth}
        \includegraphics[trim={{\heckertrimLRLR} 0 {\heckertrimLRLR} 1cm},clip,width=\textwidth]{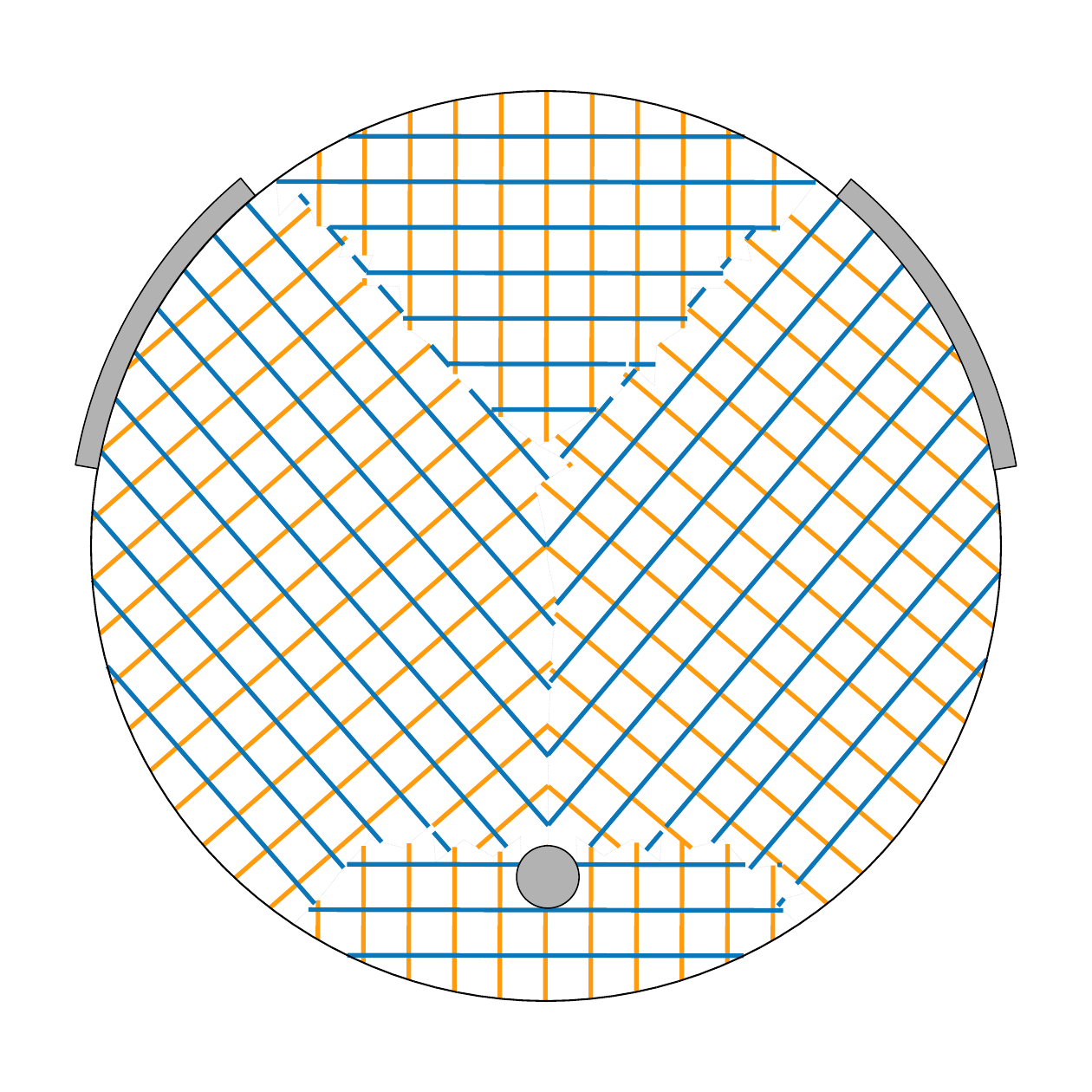}
        \caption*{Modular layout}
    \end{subfigure}    
\caption{Combining adjacent cluster regions in geometry space for $k=3$ using a 5\% area threshold.}\label{fig:merging}
\end{figure}

\subsection{Timber lattice design}

After performing clustering with $k=3$, merging, and tracing, we generate a modular beam layout that approximates the original stress trajectories with only four distinct modules composed of straight beams that interconnect at ninety degrees.
Figure~\ref{fig:angles:k3} shows the proposed roof design using timber beams of uniform cross-section.
The beams are spaced 1.8 meters on average, and this separation varies so that the modules interface cleanly at discrete nodes whenever possible.
We benchmark the modular layout against two baselines: a conventional single-grid layout (Figure~\ref{fig:angles:k1}, equivalent to $k=1$) and a fully stress-aligned layout with straight beams (Figure~\ref{fig:angles:kn}).
They represent optima for fabrication and structural efficiency, respectively.
Our design is an intermediate option, and we want to determine where it lies in the performance spectrum.
To make a fair comparison, all designs have a similar number of nodes and an equivalent total beam length.
Table~\ref{table:hecker} summarizes the input data and the results.

\begingroup
\iffullfigures\else\setkeys{Gin}{draft}\fi
\begin{figure*}[t!]
    \centering
    \begin{subfigure}[b]{\textwidth}
    \centering
        \begin{subfigure}[b]{0.32\textwidth}
            \centering
            \includegraphics[trim={0 3cm 0 0},clip,width=\textwidth]{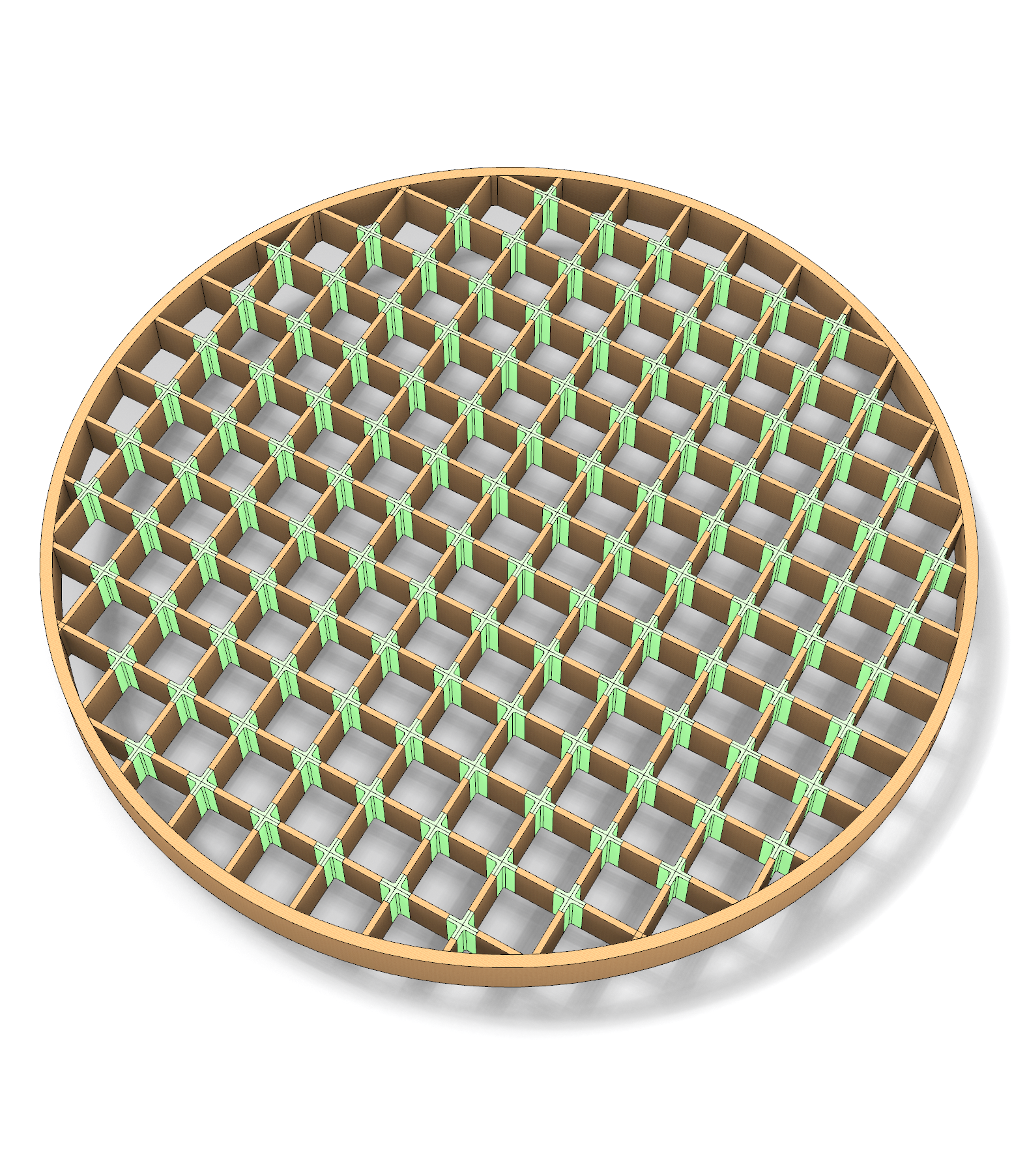}
            \vspace{-1cm}
            \caption{Single grid}\label{fig:angles:k1}
        \end{subfigure}
        \begin{subfigure}[b]{0.32\textwidth}
            \centering
            \includegraphics[trim={0 3cm 0 0},clip,width=\textwidth]{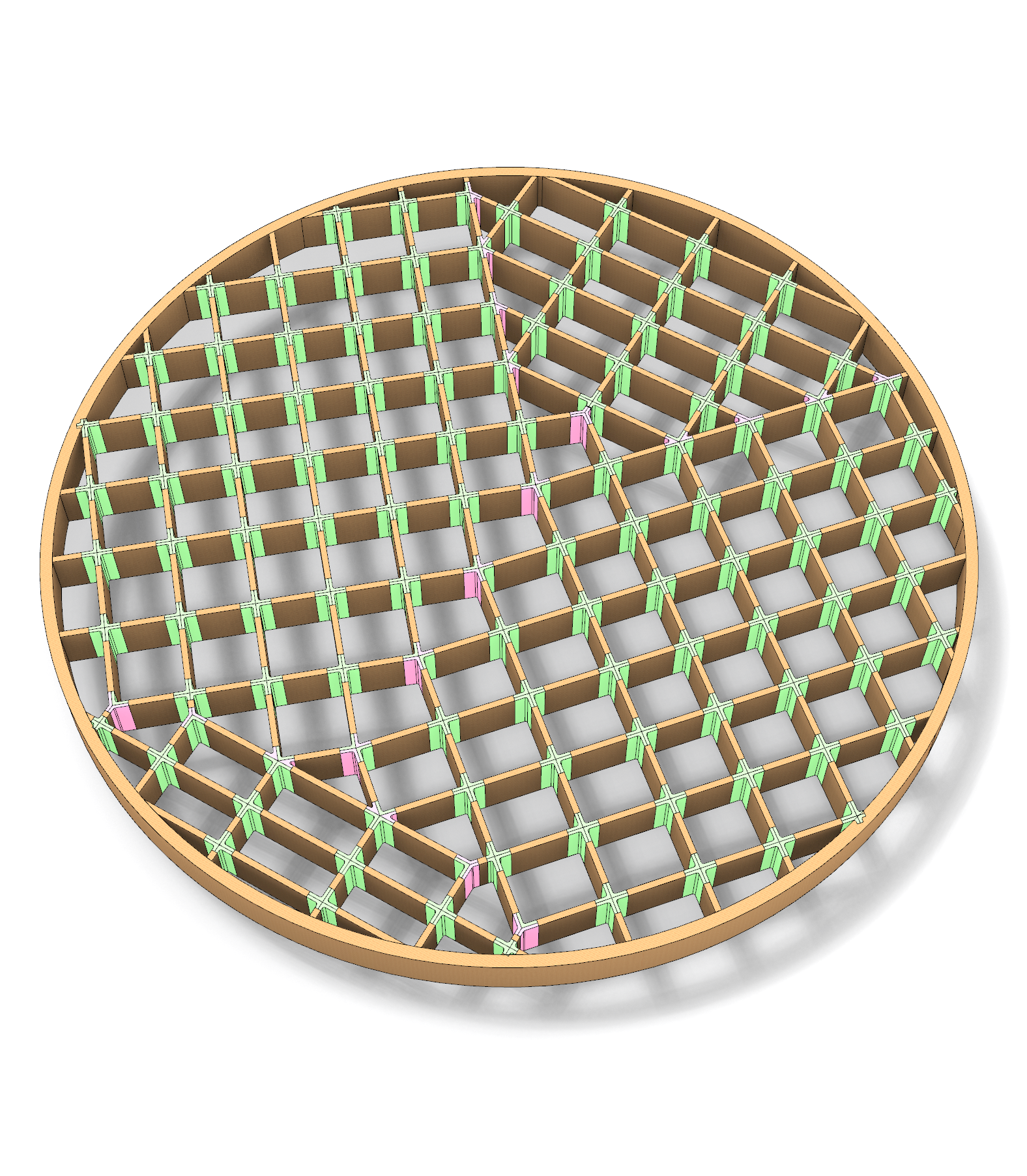}
            \vspace{-1cm}
            \caption{Modular $(k=3)$}\label{fig:angles:k3}
        \end{subfigure}
        \begin{subfigure}[b]{0.32\textwidth}
            \centering
            \includegraphics[trim={0 3cm 0 0},clip,width=\textwidth]{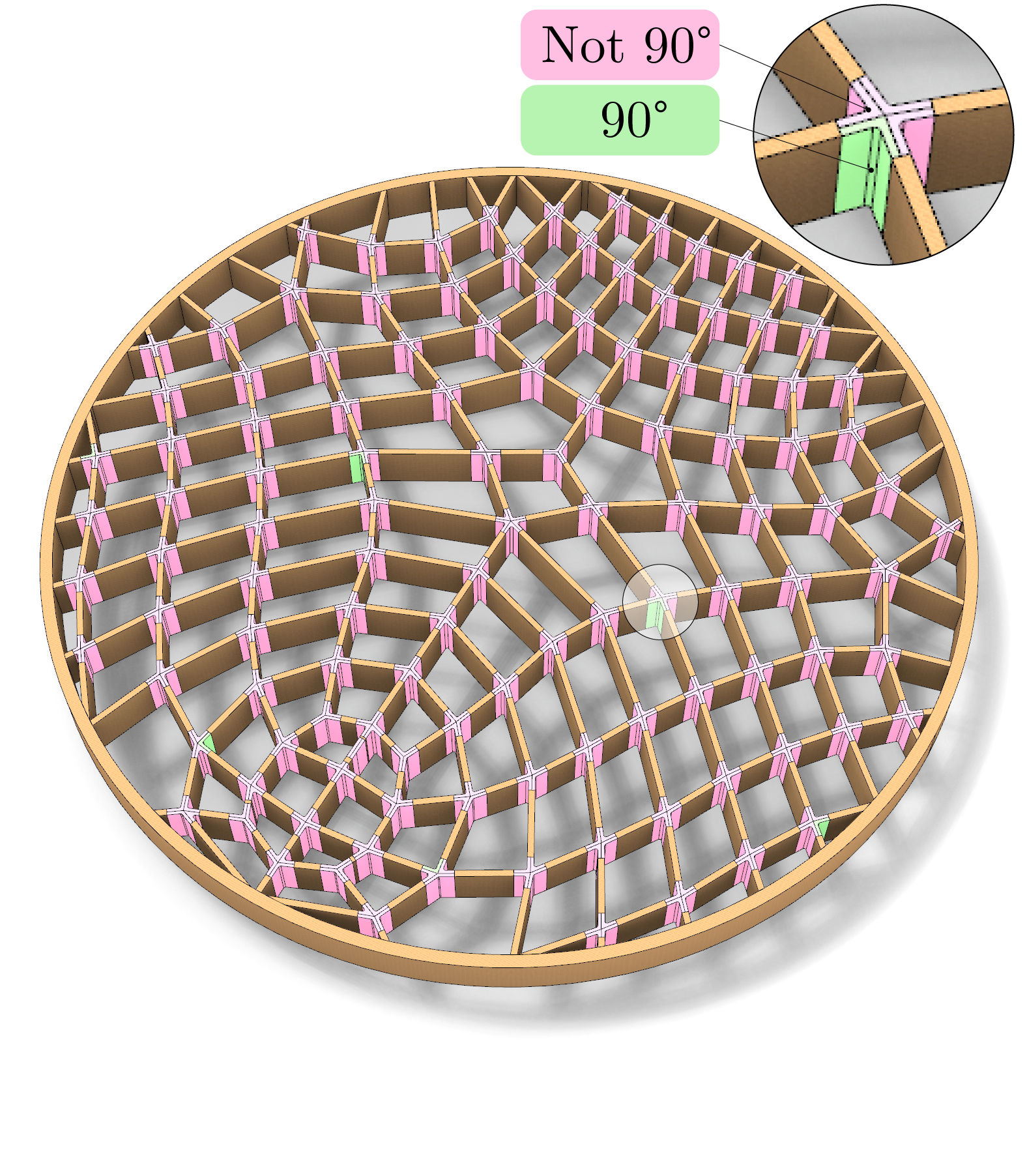}
            \vspace{-1cm}
            \caption{Stress-aligned}\label{fig:angles:kn}
        \end{subfigure}
    \end{subfigure}
    \caption{Timber lattices. The side designs optimize fabrication and structural criteria, respectively. The alternative in the middle, generated from a clustered stress field, is an intermediate solution.
    Every internal node in the lattices is colored by the connection angle between beam pairs: green denotes $90^{\circ}$ and pink indicates any non-$90^{\circ}$ angle.
    }\label{fig:angles}
\end{figure*}

\endgroup

\begin{table*}[t!]
\caption{
  Fabrication and structural performance of three planar timber lattices. 
  Fabrication metrics are evaluated at internal nodes and include unique connector-type counts and beam-angle statistics.
}\label{table:hecker}
\centering
\resizebox{\textwidth}{!}{
\begin{tabular}{@{}lrrrrrrrrr@{}}
    \toprule

    & 
    Nodes $\downarrow$&
    Connectors $\downarrow$&
    Angles $\downarrow$&
    Share $90^{\circ}$ $\uparrow$&
    Weight $\downarrow$&
    \multicolumn{2}{c}{Strain energy $\downarrow$}&
    \multicolumn{2}{c}{Avg.~bending $\downarrow$}\\

    \cmidrule(lr){2-3}
    \cmidrule(lr){4-5}
    \cmidrule(lr){6-6}
    \cmidrule(lr){7-8}
    \cmidrule(lr){9-10}
    \addlinespace[0.3em]

    & 
    \multicolumn{1}{c}{[\#]} &  
    \multicolumn{1}{c}{[\#]} &  
    \multicolumn{1}{c}{[\#]} &  
    \multicolumn{1}{c}{[\%]} &  
    \multicolumn{1}{c}{[kg/m\textsuperscript{2}]}&  
    \multicolumn{1}{c}{[kNm]} &  
    \multicolumn{1}{c}{[\%]} &  
    \multicolumn{1}{c}{[kNm]} &  
    \multicolumn{1}{c}{[\%]} \\  

    \addlinespace[0.3em]
    \midrule
    \addlinespace[0.5em]

    Single grid &
    $120$ &  
    $1$ &  
    $480$ &  
    $100.0$ &  
    $141.2$ &  
    $24.6$ &  
    $100.0$ &  
    $121.1$&  
    $100.0$\\  
    \addlinespace[0.2em]

    Modular $(k=3)$&  
    $118$ &  
    $6$ &  
    $473$ &  
    $91.8$ &  
    $139.2$&
    $20.5$ &
    $77.5$ &
    $96.9$&
    $80.0$\\
    \addlinespace[0.2em]

    Stress-aligned &
    $117$ &  
    $65$ &  
    $466$ &  
    $1.3$ &  
    $141.6$&
    $18.2$ &
    $68.9$ &
    $95.3$&
    $78.7$\\
    \addlinespace[0.1em]

    \bottomrule
  \end{tabular}
}
\end{table*}


The fabrication complexity of our design remains close to that of building a roof with one grid. 
We evaluate this at the internal nodes under two criteria: connector simplicity and uniqueness.
At each internal node, we measure the angle of incidence between consecutive beams and treat it as the connection angle at that node.
Orthogonal connection angles are preferred for construction ease.
The modular lattice emulates the construction logic of the single-grid baseline since over 91\% of its beams connect orthogonally at the internal nodes, rendering connectors that are simpler to construct.
This is unlike the stress-aligned design, where only 1.3\% of the beams intersect at ninety degrees.
Since custom connectors are a major contributor to a lattice's cost, we also count the number of unique connector types.
Compared to the fully stress-aligned alternative, which employs 65 connector types, the clustered design only needs six and thus reduces connector customization by an order of magnitude.

The timber lattice with the modular layout is not only easy to build but also structurally performant.
To determine this property, we distill the influence of the beam layout on the roof's stiffness and stress level with finite element analysis~\cite{preisinger_karambatoolkitparametric_2014a}, while keeping the structure's total weight constant.
We assign a rectangular cross-section with dimensions $1200\times160 \text{ mm}$ and elasticity modulus $E=1050\:\text{kN/cm}^{2}$ to the beams and subject them to a uniform area load $q=5$ kN/m\textsuperscript{2}, assuming rigid beam connections and similar weight-to-area ratios across designs.
The beam depth mimics that of the waffle slab precedent~\cite{antony_sustainabilityassessmentlightweight_2014}, and the area load considers dead, live, and accidental loads.
The stress-aligned lattice is the stiffest and the least stressed system, and therefore the most efficient structure.
Relative to a roof built with a single grid, it reduces the strain energy by 31\% and the average bending moment (indicative of the beam stresses) by a fifth.
Our design also performs strongly.
It cuts the strain energy by over 20\% with effectively the same stress level.
This modular beam layout delivers 72\% of the stiffness enhancement of the stress-aligned configuration, but it is ten times simpler to manufacture.

\begin{figure}[t!]
    \includegraphics[width=\textwidth]{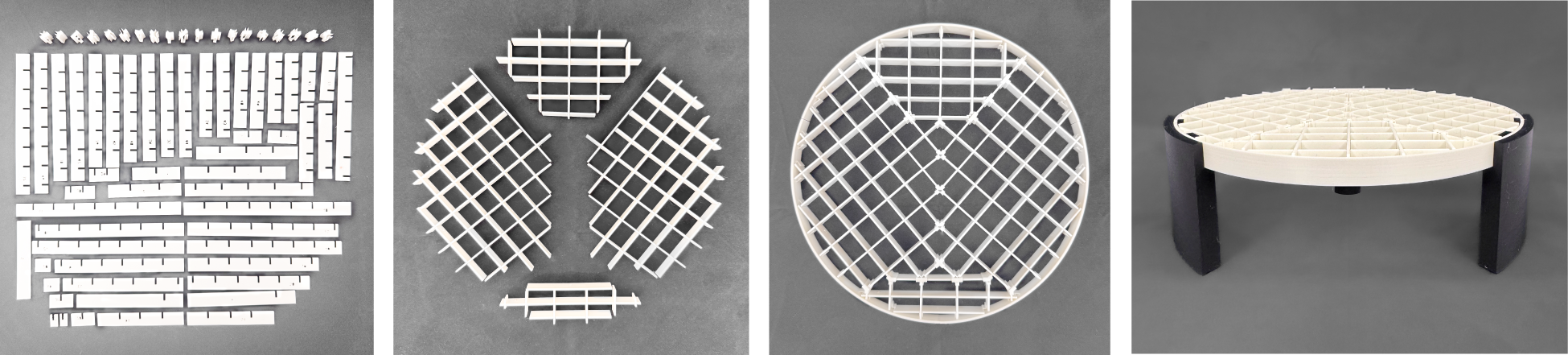}
    \caption{Physical model validating the structural and fabrication feasibility of the proposed approach for beam network design under real-world conditions. The structure is self-supporting under gravity loading.}\label{fig:tabletop}
\end{figure}

Finally, we build a 1:100 physical model to qualitatively validate the modular design's fabrication and mechanical viability under real-world constraints.
Figure~\ref{fig:tabletop} displays the progression from individual pieces to the assembled structure.
This tabletop model comprises 51 laser-cut, flat beams of variable length.
The beams are assembled into four waffle-like orthogonal modules using slot-in lap joints.
We print 19 interface connectors to join the modules, which account for only a sixth of all internal nodes.
That is, 83\% of the internal nodes are resolved with orthogonal lap joints.
The printed connectors are copies of the five unique types reported in Table~\ref{table:hecker} (the sixth type is the orthogonal lap joint), facilitating repeatability for manufacturing.
We confine the structure with a circular ring, and finally place it on two curved walls and a standalone column to match the original boundary conditions.
The completed lattice is free-standing under self-weight, and thus confirms the structural coherence of our modular design.


\section{Conclusion}\label{sec:conclusion}

We presented a method to segment principal stress fields into clusters of constant orientation.
These clusters define a blueprint onto which orthogonal grids can be pieced together to design planar, modular beam layouts.
Using principal directions as data points, the merit of this approach is to distill a stress field to guide the arrangement of modular building components for strong mechanical behavior.
A case study demonstrated that a modular timber lattice generated from a clustered field with $k=3$ achieves 72\% of the performance gain of a fully stress-aligned layout in terms of strain energy reduction relative to a single grid.
Importantly, over 90\% of the internal beams connect at right angles, and only six unique connector types resolve the lattice's 118 internal nodes, enhancing buildability through continuous straight beams and simple, repeatable connections, as we finally demonstrated with a physical tabletop model.

The scope of our approach is wide, and subsequent research could apply it to other structures, including walls and shells, under additional load cases.
Besides beam networks, our method can benefit surface-like systems that rely on controlled material orthotropy for strength and on prefabricated components for construction, such as mass timber panels or rebar mats.
The use of straight elements and simple joints may also improve prospects for reuse by simplifying assembly and disassembly.
Future work should accomplish tighter integration between vector and geometry spaces during clustering to control module sizes according to material-specific fabrication requirements.
More broadly, this work illustrates how machine learning can operationalize the design of structures that strike a balance between mechanical efficiency and fabrication ease for a resource-aware built environment.
 
\section*{Acknowledgements}

This work has been supported by the U.S. National Science Foundation under grant OAC-2118201.



\printbibliography

\end{document}